\pdfoutput=1
\documentclass[11pt]{article}
\usepackage[utf8]{inputenc}
\usepackage[T1]{fontenc}
\usepackage{lmodern}
\usepackage{textcomp}
\usepackage[margin=1in]{geometry}
\usepackage{amsmath,amssymb,bm}
\usepackage{graphicx}
\usepackage{pdflscape}
\usepackage{booktabs,multirow,array,tabularx}
\usepackage{caption,enumitem,xcolor}
\usepackage[colorlinks=true,linkcolor=blue!50!black,citecolor=blue!50!black,urlcolor=blue!50!black]{hyperref}
\setlist{itemsep=2pt,topsep=4pt}
\newcommand{\WA}{W_{\!A}}
\newcommand{\WB}{W_{\!B}}
\newcommand{\WC}{W_{\!C}}
\newcommand{\Dsrc}{\mathcal{D}_{\mathrm{src}}}
\newcommand{\Dtgt}{\mathcal{D}_{\mathrm{tgt}}}
\newcommand{\Etgt}{\mathcal{E}_{\mathrm{tgt}}}
\newcommand{\Itgt}{\mathcal{I}_{\mathrm{tgt}}}
\newcommand{\simnat}{SIM-nat}
\newcommand{\simref}{SIM-ref}
\newcommand{\ra}{$\rightarrow$}

\title{%
  \textbf{Can a Voice Change Its Medium?}\\[4pt]
  \large A 0.1\%-Parameter Bridge Between Frozen Speech Giants
}

\author{%
  \begin{tabular}{@{}>{\centering\arraybackslash}p{0.44\textwidth}@{\hspace{0.04\textwidth}}>{\centering\arraybackslash}p{0.44\textwidth}@{}}
  Shengjie Chen$^{*}$ & Bohan Li \\[5pt]
  {\small Independent Researcher} & {\small National University of Singapore} \\[3pt]
  {\small\texttt{chensj2020@gmail.com}} & {\small\texttt{bohanli1227@gmail.com}} \\[7pt]
  \multicolumn{2}{c}{\small $^{*}$Corresponding author} \\[4pt]
  \multicolumn{2}{c}{\small Repository: \url{https://www.modelscope.cn/models/OrientLuna/OrTTS-Qwen3-LFM-0.6B}}
  \end{tabular}%
}

\date{Preprint. November 2026}

\begin{document}

\maketitle

\begin{abstract}
Modern neural speech systems bind a strong generator to its jointly trained
acoustic decoder. We ask whether a strictly frozen speech generator can instead
drive an independently pretrained, frozen neural acoustic decoder through a tiny
learned interface, without retraining either endpoint. We show that a compact
feedforward temporal bridge---no attention, diffusion, or recurrence, and at
most one frame (80\,ms) of lookahead---suffices to map free-running generative
trajectories across heterogeneous frame rates and coding manifolds, using only
$\sim$0.1\% (down to 0.007\%) of the combined endpoint parameters.
\textbf{(1)~Low-cost stitching.} Across eight pairings of six generators and
three frozen decoders spanning \texttt{FSQ-iSTFT}, \texttt{RVQ}, and
\texttt{Mel-iSTFT} paradigms, sub-0.2\% bridges let a frozen generator inherit
an external decoder's strengths, e.g., LiquidCodec's $17.7\times$ faster CPU
decoding for \texttt{Qwen3-TTS} at $<2\%$ bridge overhead, or Vocos's fidelity
for \texttt{Audio8-TTS}. \textbf{(2)~What makes stitching work.} Deeply fused
source taps and warm-start adaptation enable near-native intelligibility,
whereas early semantic--speaker decoupling and coarse multi-frame latent patches
break it. A controlled \texttt{Qwen3-TTS\ra LiquidCodec} study shows why the
bridge can be so small: single-frame maps already explain most target variance,
the correspondence is frame-local, and 5\,h of data trained for about six
minutes on one GPU nearly matches the full 25\,h pool. \textbf{(3)~Downstream
deployment.} Removing the decoding bottleneck enables generator-side
co-optimization that reaches $6.1\times$--$7.4\times$ speedups on ARM64 CPUs.
These results suggest a modular, mix-and-match path for speech and omni-modal
foundation models.
\end{abstract}


\section{Introduction}
\label{sec:intro}

The \emph{Platonic Representation Hypothesis} (PRH; Huh et~al.~\cite{prh})
proposes that as deep networks scale across architectures and modalities, their
internal representations converge toward a shared statistical geometry.
\emph{Plato's Key} (Cheng et~al.~\cite{platoskey}) pushes this observation from
geometry to function: across 12 frozen text LLMs, a closed-form orthogonal
rotation and single global scale suffices to inject factual key states across
independent backbones without gradient updates (41\% median transfer
accuracy). Yet while foundation models in speech have proliferated across
autoregressive, flow-matching, and codec architectures---each offering distinct
strengths in multilingual prosody, speaker cloning, or lightweight waveform
synthesis~\cite{qwen3tts,cosyvoice,zipvoice,sparktts,vocos,liquidcodec}---their
generators and decoders remain tightly coupled in fixed generator--decoder pairs. Instead of
retraining monolithic stacks for every hardware or quality target, can an
ultra-narrow learned interface compose the complementary strengths of two
frozen speech giants?

Answering this question requires moving beyond static embeddings and recorded
waveforms. Prior codec translators such as BridgeCodec~\cite{bridgecodec}
translate deterministic \emph{analysis latents} extracted from real audio. In
free-running text-to-speech, by contrast, a generator has no ground-truth
acoustic reference and rolls forward through its own latent trajectory. We
hypothesize that once such a trajectory passes sufficient semantic--acoustic
depth, its free-running states preserve an intrinsic, temporally local
cross-medium correspondence. Under this view, a narrow feedforward bridge can
seamlessly transfer a frozen generator's output onto an external frozen
decoder whenever local acoustic structure is exposed---and should fail sharply
whenever endpoints isolate speaker conditioning or over-compress time into
coarse patches.

\paragraph{Scope of the study.}
In our primary cross-medium stitching study (\S\S\ref{sec:method}--\ref{sec:results}),
both pretrained endpoints stay strictly frozen and only the temporal bridge is
learned across locked free-running trajectories from six generators and three
decoders (\S\ref{sec:setup}). In an accompanying engineering deployment study on
\texttt{Qwen3-TTS-0.6B\ra LiquidCodec} (\S\ref{sec:stage2}), we keep the
target decoder and all 16 inter-frame codebook interfaces intact while applying
practical generator-side acceleration (4-bit QAT, predictor distillation, and
quantized-code bridge fine-tuning).

\paragraph{Contributions.}
\begin{enumerate}

\item \textbf{Ultra-narrow cross-medium stitching across frozen speech models
(\S\ref{sec:method}, \S\ref{sec:feasibility}).}
We introduce a strictly frozen generator--decoder composition framework
bridged by a compact local interface ($\le$1-frame lookahead) spanning 0.007\%--0.16\% of
combined endpoint parameters ($\ge$99.84\% frozen). Across eight tested pairings
of six generators and three frozen decoders spanning three decoding paradigms, paired renderings preserve near-native intelligibility at
minimal adaptation cost, letting frozen generators directly inherit external
decoder properties---from LiquidCodec's $17.7\times$ CPU speedup on
\texttt{Qwen3-TTS} ($<2\%$ bridge overhead) to Vocos's waveform fidelity on
\texttt{Audio8-TTS}.

\item \textbf{Structural determinants of cross-medium stitchability: enablers,
failure limits, and local alignment (\S\ref{sec:interfaces}--\ref{sec:context}).}
Evaluating heterogeneous generator taps under a unified 15-sentence English
benchmark characterizes both positive and negative drivers of narrow bridging:
deep semantic--acoustic fusion taps (cutting WER up to $10\times$) and
warm-start incremental adaptation enable transfer, whereas early
speaker-decoupled representations (\texttt{Spark}), coarse VAE patches
(\texttt{VoxCPM2}), small-pool scratch overfitting, and ASR--fidelity
mismatches define sharp limits. A controlled mechanistic case study on
\texttt{Qwen3-TTS\ra LiquidCodec} further shows why bridging can be compact:
even single-frame maps capture most target variance, matched causal and
lookahead ablations confirm tight frame-local synchronization (reaching 87.5\%
pure-AR $R^2$ under full-schedule training), and 1--5\,h of data suffices for
fast convergence.

\item \textbf{Practical on-device deployment optimization and outlook
(\S\ref{sec:stage2}).}
Once narrow-bridge stitching removes the decoding bottleneck on
\texttt{Qwen3-TTS + LiquidCodec}, we conduct a practical edge-deployment case
study combining 4-bit backbone QAT, 3-layer distillation, and 4-group geometric
residual folding ($1/2/4/8$) without altering the 16-codebook cross-frame
interface. On two 4-thread ARM64 CPUs without accelerators, this co-optimized
pipeline reaches $6.1\times$--$7.4\times$ end-to-end speedups (\texttt{RTF}
$\approx 0.31$) with clearly isolated timbre--quality trade-offs, illustrating
a general ``stitch-then-optimize'' pathway for future model families and
accelerators.

\end{enumerate}

\section{Related work}
\label{sec:related}

\paragraph{Model stitching and representation compatibility.}
The Platonic Representation Hypothesis~\cite{prh} posits statistical
convergence across independently trained networks and modalities, while
Plato's Key~\cite{platoskey} shows that closed-form orthogonal rotation plus
global scaling already enables functional state transfer across frozen text
LLMs. Related model-stitching studies connect frozen network layers through a
restricted trainable interface to test functional equivalence in vision and
language~\cite{lenc,bansal,maistitch}, where Mai et~al.~\cite{maistitch} show
that compatibility hinges on stitch depth, adapter design, and downstream
supervision. Whereas these benchmarks inspect static or observed-input states,
autoregressive and flow-matching speech generation evolves trajectories without
ground-truth acoustic frames; our study tests when such free-running generative
latents remain locally alignable across heterogeneous acoustic media.

\paragraph{Speech codec interfaces and decoder replacement.}
Neural codecs and vocoders expose incompatible interfaces spanning discrete
RVQ tokens, continuous Mel spectrograms, and grouped FSQ
coordinates~\cite{encodec,moshi,vocos,liquidcodec}. To bridge codecs directly,
BridgeCodec~\cite{bridgecodec} uses a Schr\"odinger bridge with a
Mamba-enhanced U-Net to translate waveform-encoded latents from an 8\,kHz
encoder to a 48\,kHz decoder on recorded speech at a matched 25\,Hz latent
grid. Meanwhile, LFM2.5-Audio retains Mimi's tokenizer while training a faster
detokenizer tailored to its fixed tokens~\cite{liquid25,liquidcodec}. Both
lines operate either on recorded-audio analysis latents or within a single
fixed tokenizer vocabulary; neither tests whether an ultra-compact interface
can map free-running speech trajectories across disparate frame rates and coding
paradigms into an independently pretrained, frozen decoder, nor quantifies the
minimal parameter, lookahead, and training-data budgets required.

\paragraph{Reducing intra-frame acoustic-token generation.}
Prior autoregressive codec systems~\cite{valle,cosyvoice2} and acceleration schemes
for multi-codebook generation include delayed codebook
patterns (MusicGen~\cite{musicgen}), masked parallel decoding
(SoundStorm~\cite{soundstorm}), and RVQ position-aware speculative decoding for
Qwen3-TTS~\cite{rvqspec} (whose speedup varies with draft acceptance rate). As
an on-device extension downstream of cross-medium stitching, our deployment study
deterministically folds the 15 residual steps into four geometric groups
($\lceil\log_2(15+1)\rceil=4$) while keeping the 16-codebook inter-frame interface
invariant.

\section{Stitching frozen speech components}
\label{sec:method}

Addressing \textbf{Contribution~1}, this section formalizes how an
ultra-narrow learned bridge couples two strictly frozen speech endpoints across
heterogeneous frame rates and latent manifolds.

\subsection{Problem setting and reusable components}
\label{sec:problem}

We seek to render speech from a frozen pretrained speech generator $G$ through an
independently pretrained, frozen neural acoustic decoder $\Dtgt$. Let $G$ take
text $x$ and, where supported, a speaker prompt $r$, producing computation record
$\tau = G(x,r;\xi)$ under sampling randomness $\xi$. This record contains the
native acoustic output sequence $\mathbf{z}_{1:T_{\mathrm{src}}}$ and the
tapped source feature sequence $\phi^{(l)}(\tau)\in\mathbb{R}^{T_{\mathrm{src}}\times d_{\mathrm{src}}}$
at cut $l$. Because source and target frame rates may differ ($f_{\mathrm{src}}$ vs.\
$f_{\mathrm{tgt}}$), a deterministic rate-alignment operator
$\mathcal{R}_{f_{\mathrm{src}}\to f_{\mathrm{tgt}}}$ maps source features onto
the $T$-frame target grid ($\mathcal{R}=\mathrm{Id}$ when $f_{\mathrm{src}}=f_{\mathrm{tgt}}$):
\begin{equation}
\tilde{\mathbf{z}}_{1:T} = \mathcal{R}_{f_{\mathrm{src}}\to f_{\mathrm{tgt}}}\!\left(\phi^{(l)}(\tau)\right).
\label{eq:resample}
\end{equation}
The lightweight temporal bridge $\mathcal{B}_\theta$ translates these aligned
states into the target latent manifold, after which a parameter-free fixed
interface operator $\Itgt$ formats them for $\Dtgt$, yielding the stitched waveform
\begin{equation}
\widehat W = \Dtgt\!\left(\Itgt\!\left(\mathcal{B}_\theta(\tilde{\mathbf{z}}_{1:T})\right)\right)
          = \Dtgt\!\left(\Itgt\!\left(\mathcal{B}_\theta\!\left(\mathcal{R}_{f_{\mathrm{src}}\to f_{\mathrm{tgt}}}(\phi^{(l)}(\tau))\right)\right)\right).
\label{eq:stitch}
\end{equation}
During main stitching training, $G$, $\phi^{(l)}$, $\mathcal{R}$, $\Itgt$, and
$\Dtgt$ remain strictly frozen; only the bridge weights $\theta$ are optimized.
Table~\ref{tab:trainingscope} contrasts this frozen-endpoint regime with our
separate deployment study (\S\ref{sec:stage2}).

\begin{table}[t]
\centering\small
\caption{\textbf{Trainable components in the frozen stitching and deployment
adaptation studies.} Main stitching (\S\ref{sec:results}) freezes both endpoints
and trains only $\mathcal{B}_\theta$. Deployment (\S\ref{sec:stage2})
additionally adapts the backbone, predictor, and bridge for quantized CPU
execution while keeping embedding tables, output heads, and $\Dtgt$ frozen.}
\label{tab:trainingscope}
\begin{tabularx}{\linewidth}{@{}lXX@{}}
\toprule
Component & Frozen stitching study (\S\ref{sec:results}) & Deployment adaptation (\S\ref{sec:stage2}) \\
\midrule
Source backbone & Frozen & \texttt{Q4\_0} QAT tuning, then frozen \\
Residual predictor & Frozen as part of source & 3-layer distillation (\textsc{S15}/\textsc{G4}) \\
Embedding tables \& output heads (16) & Frozen & Frozen \\
Temporal bridge $\mathcal{B}_\theta$ & Trained (65k--1.48M params) & Fine-tuned on quantized discrete codes \\
Target acoustic decoder $\Dtgt$ & Frozen & Frozen \\
\bottomrule
\end{tabularx}
\end{table}

\begin{figure}[t]
\centering
\includegraphics[width=\linewidth]{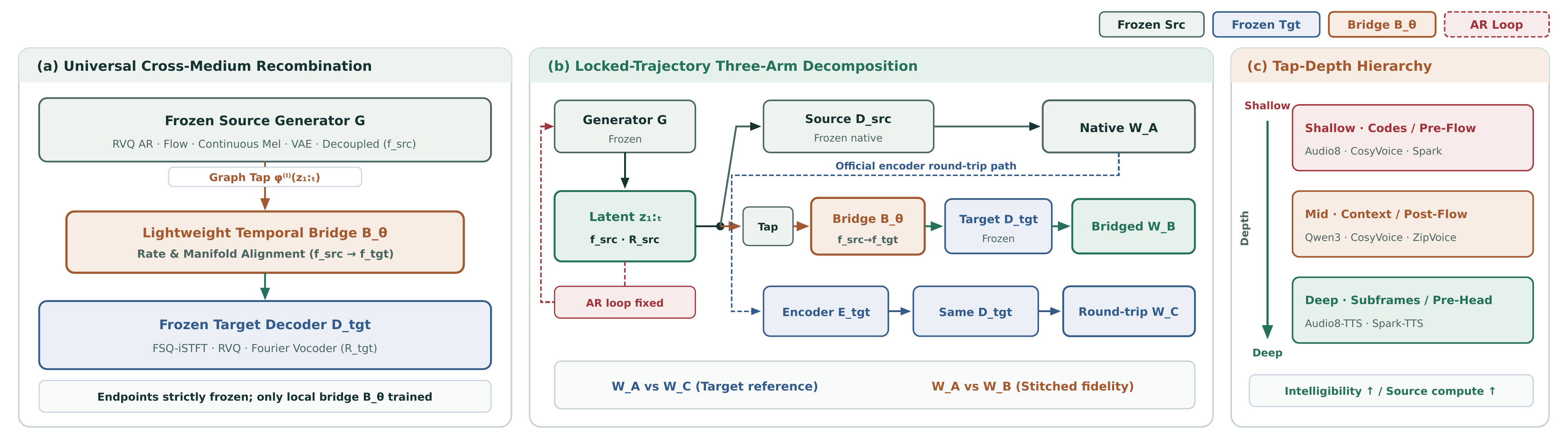}
\caption{\textbf{Stitching pretrained speech components through a minimal
learned interface.} (a)~A feedforward temporal bridge translates a selected
source representation to a frozen target decoder while both endpoints remain
frozen. (b)~Each locked source trajectory yields three paired outputs: native
$\WA$, stitched $\WB$, and target round-trip reference $\WC$ (\S\ref{sec:arms}).
(c)~Source taps across shallow, intermediate, and pre-head stages govern
cross-medium accessibility.}
\label{fig:framework}
\end{figure}

\subsection{Temporal alignment and interface anatomy}
\label{sec:bridge}

On our rate-matched flagship pairing Qwen3-TTS-0.6B\ra LiquidCodec
(12.5\,Hz $\to$ 12.5\,Hz), $\mathcal{R}=\mathrm{Id}$ and $T=T_{\mathrm{src}}$.
The source tap reads the 512-dimensional dequantized sum
$\tilde{\mathbf{z}}_t = \sum_{j=0}^{15} e_j(c_{t,j})\in\mathbb{R}^{512}$ of the
16 predicted RVQ embeddings. We standardize $\tilde{\mathbf{z}}_t$ using
training-set statistics $\mathbf{u}_t=(\tilde{\mathbf{z}}_t-\bm\mu_z)\oslash\bm\sigma_z\in\mathbb{R}^{512}$,
append one trailing zero-padded sentinel frame ($t=T+1$) for causal flush, and
concatenate a 2-bit validity/EOF flag $\mathbf{f}_t\in\{0,1\}^2$ (with
$\mathbf{f}_{1:T}=(0,1)$ and $\mathbf{f}_{T+1}=(1,0)$).

The standard 1.48M-parameter (\texttt{1,476,656} params) bridge is a pure
feedforward ConvNet without attention or recurrence, combining two parallel
pathways: a local skip/short-window branch $\mathbf{h}_t^{\mathrm{loc}}\in\mathbb{R}^{512}$
to preserve frame-local acoustic detail, and a 6-layer causal dilated
depthwise-separable ConvNet $\mathbf{x}^{(m)}\in\mathbb{R}^{256}$ ($m=1,\dots,6$)
fed by $[\mathbf{u},\mathbf{f}]\in\mathbb{R}^{514}$ via
$\mathbf{x}^{(0)}=\sigma(\mathrm{Conv}_{1\times1}([\mathbf{u},\mathbf{f}]))$
to aggregate multi-scale coarticulatory context:
\begin{align}
\mathbf{h}_t^{\mathrm{loc}} & = \mathbf{W}_r\mathbf{u}_t +
 \mathbf{W}_u\,\sigma\!\left(\mathrm{Conv1d}_{k=3}^{\mathrm{left}}(\mathbf{u})_t\right),
\nonumber\\
\mathbf{x}^{(m)} & = \mathbf{x}^{(m-1)}+
 \sigma\!\left(\mathrm{PW}_m\!\left(
 \sigma\!\left(\mathrm{DW}_{k=3,d_m}^{\mathrm{left}}(\mathbf{x}^{(m-1)})\right)\right)\right),
\label{eq:bridge}
\end{align}
where $\sigma$ is SiLU, the local convolution ($k=3$, $512\to 256$) feeds
$\mathbf{W}_u\in\mathbb{R}^{512\times 256}$ alongside the framewise skip matrix
$\mathbf{W}_r\in\mathbb{R}^{512\times 512}$, and dilations
$d_m\in\{1,2,4,8,16,32\}$ yield a $1+\sum_{m=1}^{6}2d_m=127$-frame one-sided
receptive field. Source inspection confirms that every $k=3$ convolution uses
\emph{strict left-only zero padding} $(2d_m, 0)$ (and $(2,0)$ in the local branch),
so index $s$ depends only on $\{s-126,\ldots,s\}$. Evaluating the merged
features at offset index $s=t+\Delta\in\{2,\ldots,T+1\}$ with $\Delta=+1$
(80\,ms lookahead at 12.5\,Hz; the sentinel absorbs $t=T$) therefore covers an
exact window of \textbf{$\{t-125,\ldots,t,t+1\}$} (127 frames total) without
peeking at $t+2$ or beyond.

Given merged features $\mathbf{h}^{\mathrm{loc}}_{t+\Delta}+\mathbf{W}_e\mathbf{x}^{(6)}_{t+\Delta}$
(where $\mathbf{W}_e\in\mathbb{R}^{512\times 256}$ expands channels back to 512),
a bounded projection $\mathbf{W}_o\in\mathbb{R}^{48\times 512}$ maps states into
48 continuous coordinates of LiquidCodec's $12\times 4$ grouped FSQ domain
($[8,7,6,6]$ levels per group):
\begin{align}
\hat{\mathbf{q}}_t & = \mathbf{m}+\mathbf{h}\odot\tanh\!\left[
\mathbf{W}_o\!\left(\mathbf{h}^{\mathrm{loc}}_{t+\Delta}+
\mathbf{W}_e\mathbf{x}^{(6)}_{t+\Delta}\right)+\mathbf{b}_o\right],
\nonumber\\
\mathbf{b}_o & = \operatorname{atanh}\!\left[
\operatorname{clip}\!\left((\bm\mu_q-\mathbf{m})\oslash\mathbf{h},\,-0.99,\,0.99\right)\right],
\label{eq:head}
\end{align}
where $\mathbf{m}=(\mathbf{lo}+\mathbf{hi})/2$ and $\mathbf{h}=(\mathbf{hi}-\mathbf{lo})/2$
bound valid FSQ ranges. In the source implementation, $\mathbf{W}_r$ uses
orthogonal initialization, the local convolution uses Kaiming uniform initialization,
$(\mathbf{W}_u,\mathbf{W}_e,\mathbf{W}_o)$ use Xavier uniform initialization
with $\mathrm{gain}=0.01$, and $\mathbf{b}_o$ aligns the initial output to
the empirical target mean $\bm\mu_q$. Notice that $\hat{\mathbf{q}}_t$ enters
LiquidCodec's frozen $\Dtgt$ (\texttt{from\_quantizer} via fixed
$\Itgt(\hat{\mathbf{q}})=\texttt{project\_out}(\hat{\mathbf{q}})$) directly as
continuous float32 FSQ coordinates \emph{without discrete rounding or STE},
ensuring smooth end-to-end gradient flow into $\theta$ during training and
zero extra quantization loss at inference. Target interfaces for Mimi (512-dim
normalized \texttt{decode\_latent}), Vocos (interpolated 100-bin log-Mel), and
scaled \texttt{65K/194K/513K} bridges follow the exact same frozen-decoder
contract and are summarized in Appendix~\ref{app:protocols}.

\subsection{Training objective and supervision}
\label{sec:bridgetraining}

For the flagship Qwen3-TTS\ra LiquidCodec pairing, supervision uses target
coordinates $\mathbf{q}_{1:T}=\Etgt(\WA)$ extracted from native source waveform
$\WA$ and the corresponding target-codec round-trip waveform
$\WC=\Dtgt(\Itgt(\mathbf{q}_{1:T}))$. Full waveform--coordinate training
minimizes
\begin{equation}
\mathcal{L}_{\mathrm{bridge}} =
\underbrace{\mathcal{L}_{\mathrm{MR\text{-}STFT}}(\widehat W,\WC) + 0.05\,\mathcal{L}_{\mathrm{L1}}(\widehat W,\WC)}_{\mathcal{L}_{\mathrm{wave}}(\widehat W,\WC)}
+\lambda_{\mathrm{coord}}\,\frac{1}{T}\sum_{t=1}^{T}
\mathcal{L}_{\mathrm{Huber}}\!\left(
\frac{\hat{\mathbf{q}}_t-\mathbf{q}_t}{\mathbf{s}_{\mathrm{FSQ}}}\right),
\label{eq:loss}
\end{equation}
where $\widehat W=\Dtgt(\Itgt(\hat{\mathbf{q}}_{1:T}))$,
$\mathcal{L}_{\mathrm{MR\text{-}STFT}}$ sums spectral convergence and log-magnitude
L1 across three resolutions ($n_{\mathrm{fft}}\in\{256,512,1024\}$,
$\mathrm{hop}=n_{\mathrm{fft}}/4$), $\mathcal{L}_{\mathrm{L1}}$ is target-RMS
normalized waveform L1, and $\mathcal{L}_{\mathrm{Huber}}$ ($\delta=1.0$) is
normalized by $\mathbf{s}_{\mathrm{FSQ}} = 0.25\times$ the FSQ quantization interval. On full waveform--coordinate
runs, $\lambda_{\mathrm{coord}}$ is calibrated once at initialization so median
coordinate gradient norm equals $0.2\times$ median waveform gradient norm
($\lambda_{\mathrm{coord}}=19.20$ in standard configuration), while lightweight
architecture and data-scaling ablations (\S\ref{sec:context}) optimize the
coordinate Huber term directly under matched schedules (Appendix~\ref{app:protocols}).
The full training pool comprises 19,842 streams (1,127,568 frames;
25.06\,h; 35 voices): 19,095 waveform re-encoded trajectories and 747
free-running native AR trajectories (Appendix~\ref{app:protocols}). Data-scaling
experiments (\S\ref{sec:context}) evaluate 1\,h (549 streams), 5\,h (2,882 streams), and 25\,h under the identical 100k-clip schedule.

\section{Experimental design}
\label{sec:setup}

\subsection{Model coverage and locked-trajectory protocol}
\label{sec:coverage}
\label{sec:arms}

Our main stitching matrix spans six open-source speech generators---Qwen3-TTS-0.6B~\cite{qwen3tts}
(12.5\,Hz, 16-codebook RVQ AR), Audio8-TTS~\cite{audio8} (21.5\,Hz, 10-codebook RVQ AR),
CosyVoice-300M~\cite{cosyvoice} (25\,Hz and 50\,Hz semantic-token + flow),
ZipVoice-Distill~\cite{zipvoice} (93.75\,Hz continuous Mel flow), VoxCPM2~\cite{voxcpm2}
(6.25\,Hz continuous VAE latent patches), and Spark-TTS-0.5B~\cite{sparktts}
(50\,Hz decoupled BiCodec)---evaluated across eight source--decoder pairings targeting three frozen neural acoustic decoders
spanning the main decoding paradigms: LiquidCodec~\cite{liquidcodec} (12.5\,Hz,
$12\times 4$ FSQ-iSTFT, 36.4M decoder), Mimi~\cite{moshi} (12.5\,Hz,
8-codebook RVQ), and Vocos~\cite{vocos} (93.75\,Hz 100-band Mel-iSTFT).

To eliminate sampling variance across decoding paths, every request locks one
computation record $\tau$ (sharing the exact linguistic and prosodic plan) and
renders three paired waveforms:
\begin{equation}
\WA = \Dsrc(\mathbf{z}_{1:T_{\mathrm{src}}}), \qquad
\WB = \Dtgt\!\left(\Itgt\!\left(\mathcal{B}_\theta(\mathcal{R}_{f_{\mathrm{src}}\to f_{\mathrm{tgt}}}(\phi^{(l)}(\tau)))\right)\right), \qquad
\WC = \Dtgt\!\left(\Etgt(\WA)\right).
\label{eq:arms}
\end{equation}
Here $\WA$ is the source model's native waveform, $\WB$ is the stitched output
from Eq.~\eqref{eq:stitch}, and $\WC$ is the official target-codec round-trip
reference applied to $\WA$, isolating the target medium's ideal reconstruction
ceiling on that exact utterance.

\subsection{Evaluation suites, denominators, and objective judges}
\label{sec:judges}

Cross-decoder comparisons (Table~\ref{tab:decoders}) use $N=40$ paired
multilingual requests spanning 10 unique texts $\times$ 4 speakers
(\texttt{680} total evaluation units: \texttt{568} normalized English words across 32 EN
requests, \texttt{60} Chinese characters across 4 ZH requests, and \texttt{52} mixed
tokens across 4 MIX requests). Source-interface probes (Table~\ref{tab:tap})
evaluate \emph{all six} non-Qwen configurations under a unified zero-exposure
15-sentence English benchmark (\texttt{300} Whisper-normalized words / \texttt{298} raw
words, verified 0-overlap against our 568-utterance training and cross-model probe prompt pool, anchored to
clean female prompt \texttt{en\_female\_01}). Frame-level ablations
(Table~\ref{tab:context}) evaluate 168 held-out clips (16,805 frames; 0.37\,h;
20 voices), explicitly separating the \texttt{144} re-encoded clips (15,561 frames) from
the \textbf{\texttt{24} pure-autoregressive clips (1,244 frames: 12 3-layer \textsc{S15} + 12 5-layer \textsc{P5} residual-predictor runs)}.

Intelligibility uses Whisper-large-v3~\cite{whisper} (EN WER and language-routed
MIX MER) and Paraformer-zh~\cite{paraformer} (ZH CER). Speaker matching uses
Seed-TTS-Eval WavLM-SV~\cite{seedtts,wavlm}: \simnat{} compares against $\WA$,
while \simref{} compares against the prompt audio. Acoustic quality reports
16\,kHz speech-mode ViSQOL~\cite{visqol} (using $\WA$ as reference in Stage I,
and \emph{same-codes} official Qwen 12.5\,Hz (\texttt{12Hz}) decodes in Stage II via
\texttt{resample\_poly}, Appendix~\ref{app:protocols}), UTMOS~\cite{utmos}, and Meta
Audiobox Aesthetics~\cite{audiobox} PQ/CE. Variance explained is defined as
$R^2 = 1 - \sum(\hat{\mathbf{q}}-\mathbf{q})^2 / \sum(\mathbf{q}-\bar{\mathbf{q}}_{\mathrm{train}})^2$
evaluated uniformly over held-out frames, where $\bar{\mathbf{q}}_{\mathrm{train}}$
is the training-set target mean.

\section{Evidence for pretrained speech model stitching}
\label{sec:results}
\label{sec:stage1}

\subsection{Feasible pairings and quality--efficiency operating points}
\label{sec:feasibility}

\begin{table}[t]
\centering
\caption{\textbf{Paired cross-decoder comparisons on 40 multilingual requests}
(10 unique texts $\times$ 4 speakers = 680 units: 568 EN + 60 ZH + 52 MIX).
RT denotes target-codec round-trip reference $\WC$; \simnat{} compares to $\WA$.}
\label{tab:decoders}
\resizebox{\linewidth}{!}{%
\begin{tabular}{@{}lrrrrrrr@{}}
\toprule
Generator \& output path & Total err (680) & EN WER & ZH CER & MIX MER & \simref{} & \simnat{} & ViSQOL \\
\midrule
Qwen-Base native (12.5\,Hz) & 1.03\% (7/680) & 1.06\% & 0.0\% & 1.92\% & 0.5409 & 1.0000 & -- \\
\textbf{Qwen\ra LiquidCodec} (1.48M) & \textbf{1.18\% (8/680)} & \textbf{0.88\%} & \textbf{0.0\%} & 5.77\% & \textbf{0.3783} & \textbf{0.6734} & \textbf{2.290} \\
\quad Qwen native\ra LiquidCodec RT & 0.74\% (5/680) & 0.70\% & 0.0\% & 1.92\% & 0.5032 & 0.8803 & 3.291 \\
Qwen\ra Mimi (1.71M) & 1.32\% (9/680) & 0.88\% & 0.0\% & 7.69\% & 0.3208 & 0.5446 & 1.706 \\
\quad Qwen native\ra Mimi RT & 0.88\% (6/680) & 0.70\% & 0.0\% & 3.85\% & 0.4576 & 0.7694 & 2.369 \\
Qwen\ra Vocos (0.47M) & 1.62\% (11/680) & 0.88\% & 0.0\% & 11.54\% & 0.3000 & 0.4296 & 1.569 \\
\quad Qwen native\ra real Mel\ra Vocos RT & 0.74\% (5/680) & 0.70\% & 0.0\% & 1.92\% & 0.5304 & 0.9503 & 4.416 \\
\midrule
Audio8-TTS native (44.1\,kHz) & 1.18\% (8/680) & 0.88\% & 0.0\% & 5.77\% & 0.4068 & 1.0000 & -- \\
Audio8-TTS\ra LiquidCodec (adapted) & 4.26\% (29/680) & 3.35\% & 5.0\% & 13.46\% & 0.3681 & 0.5719 & 1.519 \\
\quad Audio8-TTS native\ra LiquidCodec RT & 1.32\% (9/680) & 1.06\% & 0.0\% & 5.77\% & 0.4291 & 0.8656 & 3.534 \\
\textbf{Audio8-TTS\ra Vocos} (temporal) & \textbf{1.32\% (9/680)} & \textbf{0.88\%} & \textbf{0.0\%} & 7.69\% & \textbf{0.4165} & \textbf{0.7694} & \textbf{3.008} \\
\quad Audio8-TTS native\ra real Mel\ra Vocos RT & 1.47\% (10/680) & 0.88\% & 0.0\% & 9.62\% & 0.4211 & 0.9401 & 4.436 \\
\bottomrule
\end{tabular}}
\end{table}

\begin{figure}[t]
\centering
\includegraphics[width=\linewidth]{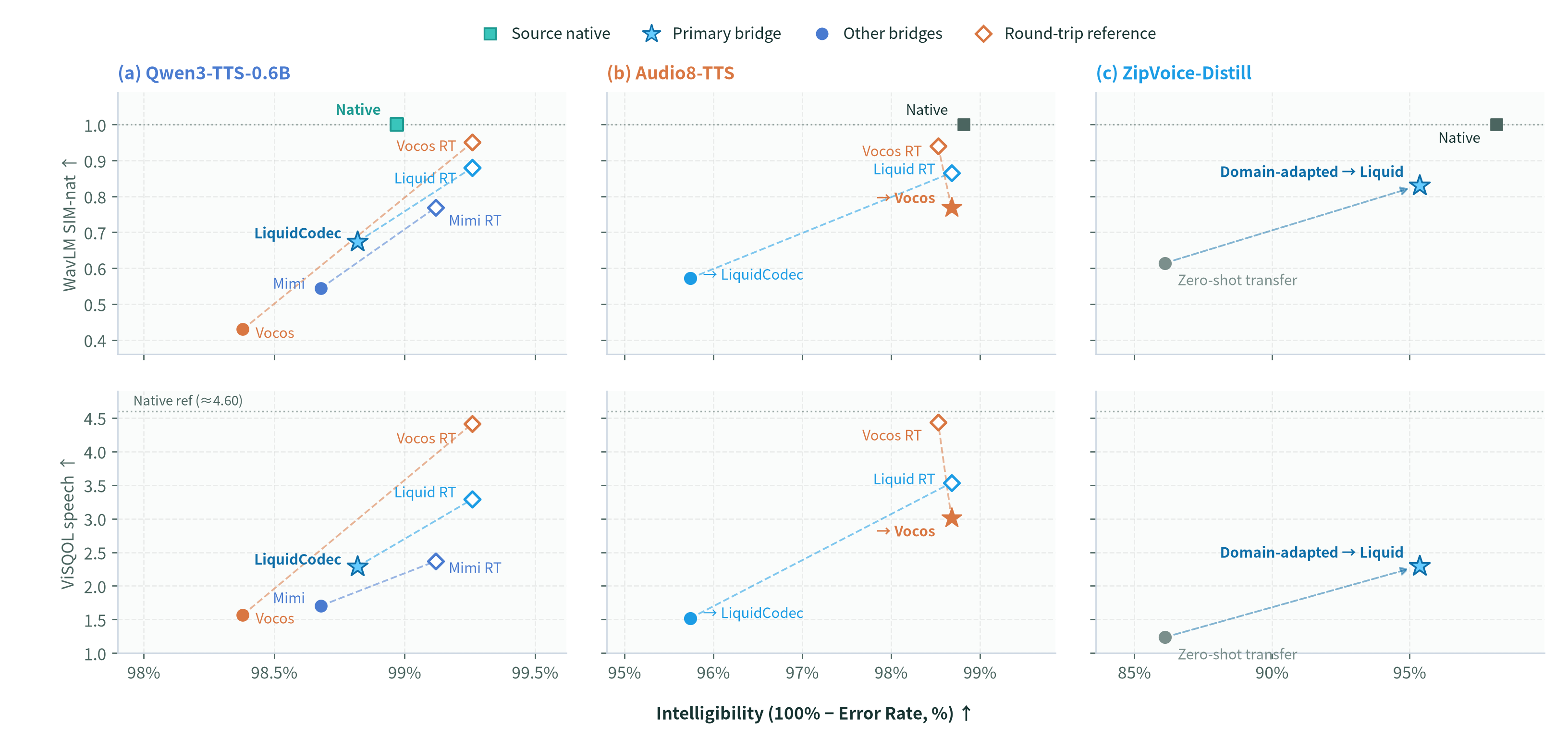}
\caption{\textbf{Intelligibility and fidelity across source--target pairings.}
(a)~Qwen3-TTS-0.6B paired with LiquidCodec, Mimi, and Vocos (40 multilingual
requests). (b)~Audio8-TTS paired with LiquidCodec and Vocos (40 requests).
(c)~ZipVoice-Distill paired with LiquidCodec across 3 unseen speakers (6 EN,
108 words) to isolate cross-speaker generalization (\texttt{13.89\% \ra 4.63\%} WER);
see Table~\ref{tab:tap} for ZipVoice on the unified 15 EN (300-word) benchmark.
Open diamonds indicate target round-trip references $\WC$.}
\label{fig:costquality}
\end{figure}

Table~\ref{tab:decoders} and Fig.~\ref{fig:costquality} address
\textbf{Contribution~1} across all six source--target pairs. For
\texttt{Qwen3-TTS\ra LiquidCodec}, a compact 1.48M-parameter bridge preserves
near-native intelligibility (1.18\% aggregate error vs.\ 1.03\% native; 0.0\%
Mandarin CER) alongside moderate speaker transfer (\simnat{} 0.673, ViSQOL
2.290). By swapping out Qwen's native ConvNet decoder without retraining
either endpoint, the stitched path inherits LiquidCodec's $17.70\times$ net
4-thread CPU decoding speedup (Table~\ref{tab:cpu_iso}, 4,844\,ms to 274\,ms
per 10\,s audio), with the streaming bridge ($\Delta=+1$, 80\,ms lookahead) itself adding under 2\% (5.45\,ms)
of decoder-path latency.

Across target codecs, ASR intelligibility decouples sharply from acoustic
fidelity: \texttt{Qwen\ra Vocos} retains low English WER (0.88\%) yet drops to
low perceptual fidelity (ViSQOL 1.569, \simnat{} 0.430) despite Vocos's high
round-trip score, and mixed-language MER increases across every stitched target.
Conversely, on \texttt{Audio8-TTS} the target ranking flips---\texttt{Vocos}
clearly outperforms adapted \texttt{LiquidCodec} (ViSQOL 3.01 vs.\ 1.52)---showing
that round-trip quality alone cannot predict cross-manifold compatibility.

\subsection{Source interface accessibility under unified 15 EN evaluation}
\label{sec:interfaces}

\begin{landscape}
\begin{table}[p]
\centering
\caption{\textbf{Unified 15 EN (300 Whisper-normalized words, 298 raw words)
interface and adaptation probes into frozen LiquidCodec} (\texttt{en\_female\_01}
reference; Qwen appears in Table~\ref{tab:decoders}). All six rows share the
identical zero-exposure text pool. Audio8 and ZipVoice are newly expanded onto
this unified protocol (\texttt{Fig.~\ref{fig:costquality}(c)} preserves the separate
3-unseen-speaker ZipVoice generalization curve).}
\label{tab:tap}
\footnotesize
\setlength{\tabcolsep}{3.0pt}
\renewcommand{\arraystretch}{1.28}
\begin{tabular}{@{}>{\raggedright\arraybackslash}p{0.14\linewidth}>{\raggedright\arraybackslash}p{0.08\linewidth}>{\raggedright\arraybackslash}p{0.09\linewidth}>{\raggedright\arraybackslash}p{0.12\linewidth}>{\raggedright\arraybackslash}p{0.13\linewidth}>{\raggedright\arraybackslash}p{0.12\linewidth}>{\raggedright\arraybackslash}p{0.13\linewidth}>{\raggedright\arraybackslash}p{0.11\linewidth}@{}}
\toprule
Source ($f_{\mathrm{src}}$) & Bridge params & Native / RT WER & Setting A & Setting B & Setting C & \simnat{} (A / B / C) & ViSQOL (A / B / C) \\
\midrule
Audio8-TTS (21.5\,Hz) & 154k (0.15M) & 1.33\% / 1.33\% & 54.00\% (code sum) & 14.00\% (post-history) & \textbf{5.33\%} (subframes) & 0.128 / 0.388 / 0.385 & 1.76 / 2.17 / 2.00 \\
CosyVoice-300M (25\,Hz) & 157k (0.16M) & 4.33\% / 3.67\% & 92.67\% (pre-flow) & 41.00\% (post-flow Mel) & \textbf{30.00\%} (gen-adapted) & 0.072 / 0.359 / 0.431 & 1.34 / 2.10 / 1.80 \\
CosyVoice-300M (50\,Hz) & 157k (0.16M) & 3.00\% / 3.33\% & 43.67\% (pre-flow) & \textbf{29.33\%} (post-flow Mel) & -- & 0.068 / 0.309 & 1.33 / 1.95 \\
ZipVoice-Distill (93.75\,Hz) & 334k (0.33M) & 2.00\% / 2.00\% & 3.67\% (zero-shot) & \textbf{1.33\%} (incremental) & 2.00\% (scratch) & 0.457 / 0.616 / 0.488 & 2.50 / 2.48 / 1.20 \\
VoxCPM2 (continuous VAE) & 149k (0.15M) & 1.33\% / 1.33\% & 59.33\% (point\_patch) & 83.67\% (history\_patch) & 57.00\% (EN-adapted) & 0.062 / 0.071 / 0.045 & 1.69 / 1.64 / 1.67 \\
Spark-TTS-0.5B (50\,Hz) & 892k / 129k & 0.67\% / 1.67\% & 103.3--109.3\% (shallow) & -- & \textbf{21.00\%} (pre-head) & 0.009 / 0.058 & 1.28 / 1.52 \\
\bottomrule
\end{tabular}
\end{table}
\end{landscape}

Turning to \textbf{Contribution~2}, Table~\ref{tab:tap} evaluates all five
non-Qwen architectures (six configurations) under the unified 15 EN protocol
with sub-1\% bridge footprints (129k--892k parameters):
\begin{itemize}
\item \textbf{Deeper acoustic taps unlock linguistic content.} On Audio8-TTS,
tapping subframe features rather than summed discrete codes cuts WER by
$10\times$ (54.00\% \ra 5.33\%). Likewise, CosyVoice-300M post-flow Mel
features consistently outperform pre-flow semantic tokens at both 25\,Hz and
50\,Hz, with generated-domain adaptation reducing 25\,Hz error further to 30.00\%.
\item \textbf{Warm-start adaptation outperforms small-pool fitting.} For
continuous flow-matching ZipVoice-Distill, zero-shot bridging reaches 3.67\%
WER, whereas incremental warm-start adaptation improves to \textbf{1.33\%}
(surpassing native's 2.00\%) with strong speaker consistency (\simnat{} 0.616);
fitting from scratch on 16 single-speaker clips severely overfits spectral
envelopes (ViSQOL 1.20 vs.\ 2.48).
\item \textbf{Structural failure boundaries.} Decoupled Spark-TTS fails at
shallow semantic taps ($>$100\% WER) and recovers only partial intelligibility
at pre-head states (21.00\% WER) with near-zero identity transfer. Coarse
continuous VAE patches in VoxCPM2 remain at 57\%--84\% WER across all taps,
confirming that small local bridges cannot span separated speaker pathways or
heavily compressed temporal grids.
\end{itemize}

\subsection{Why the bridge can be small: local alignment, frame synchronization, and scaling}
\label{sec:context}

\begin{figure}[t]
\centering
\includegraphics[width=\linewidth]{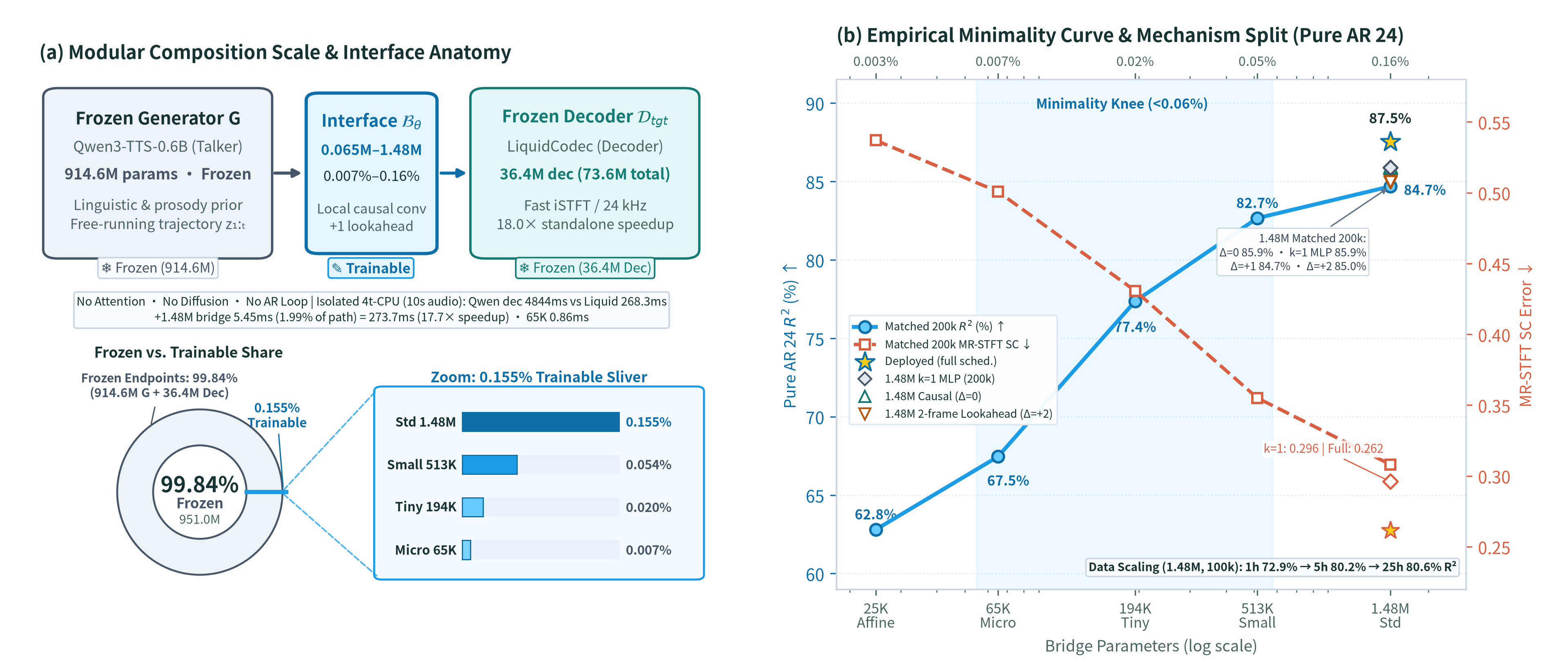}
\caption{\textbf{Conceptual scale and empirical bridge minimality on
Qwen3-TTS-0.6B\ra LiquidCodec.} (a)~Frozen endpoints (914.6M Talker + 36.4M
LiquidCodec Decoder = 951.0M, 99.84\% of total parameters) vs.\ the minimal
trainable feedforward bridge (0.155\% sliver at 1.48M, zoomed down to 65.1k /
0.007\%), adding just 0.86--5.45\,ms per 10\,s audio on 4 CPU threads.
(b)~Pure-autoregressive (24 clips) variance explained $R^2$ and MR-STFT SC across
matched 200k-clip parameter scales (25K--1.48M), plus matched 1.48M ablations
($k=1$ MLP, $\Delta=0,+1,+2$), separate full-schedule deployed star (87.5\% $R^2$),
and matched 100k-clip data scaling (1\,h \ra 5\,h \ra 25\,h).}
\label{fig:minimality}
\end{figure}

Completing \textbf{Contribution~2} via a controlled mechanistic case study on
\texttt{Qwen3-TTS\ra LiquidCodec}, Table~\ref{tab:context} and
Fig.~\ref{fig:minimality} isolate why free-running Qwen trajectories align
cleanly through an ultra-narrow interface on the 168-clip held-out split
(\texttt{144} encoded + \texttt{24} pure-AR):
\begin{enumerate}
\item \textbf{Intrinsic local correspondence without temporal context.}
On pure-AR trajectories, a 24.6k single-frame affine projection already
explains 62.8\% of target variance, while a schedule-matched 1.48M single-frame
MLP ($k=1$, zero temporal context) reaches 85.9\% $R^2$ (0.296 MR-STFT SC)---demonstrating that most cross-medium geometry is locally accessible at the 512-dim dequantized tap.
\item \textbf{Tight frame-level synchronization and training-schedule refinement.}
Under a matched 200k-clip coordinate-Huber schedule at 1.48M parameters,
strict causality ($\Delta=0$, 85.9\% pure-AR $R^2$, 0.298 MR-STFT SC) performs
closely alongside $\Delta=+1$ (84.7\% / 0.308) and $\Delta=+2$ (85.0\% / 0.299),
indicating that short-budget alignment is governed primarily by current-frame
locality rather than multi-frame lookahead. Extending the deployed $\Delta=+1$
(80\,ms) streaming bridge across its full multi-stage schedule further lifts pure-AR
$R^2$ to \textbf{87.5\%} and cuts MR-STFT SC to \textbf{0.262}. Shifting
evaluation targets by $\pm 1$ frame raises MSE by $10\text{--}12\times$ across
the deployed and matched 1.48M models, confirming tight frame-level synchronization.
\item \textbf{Parameter minimality and low-data saturation.}
Shrinking the bridge under the same 200k schedule to \texttt{513K}, \texttt{194K},
and \texttt{65K} parameters (down to 0.0068\% of frozen endpoints; $<1$\,ms CPU latency at 65K) retains 82.7\%, 77.4\%, and 67.5\% pure-AR $R^2$. Under a
matched 100k-clip schedule at 1.48M parameters, 1\,h (72.9\%) and 5\,h (80.2\%)
converge within minutes on one GPU and nearly saturate full 25\,h short-budget
performance (80.6\%, complete metrics in Table~\ref{tab:context}).
\end{enumerate}

\begin{table}[t]
\centering
\caption{\textbf{Mechanism decomposition, parameter minimality, and data-scaling
ablations on Qwen3-TTS\ra LiquidCodec.} All rows evaluate the identical 168-clip
held-out set (16,805 total frames = \texttt{144} re-encoded + \texttt{24} pure-AR,
1,244 pure-AR frames). Each group states its exact training schedule (details in
Appendix~\ref{app:protocols}); MR-STFT SC denotes multi-resolution STFT spectral
convergence. CPU latency is measured isolated on 4 workstation threads (10.0\,s = 125 frames, FP32).}
\label{tab:context}
\small
\resizebox{\linewidth}{!}{%
\begin{tabular}{@{}llrrrrrr@{}}
\toprule
Study (schedule) & Variant (Params / Endpoint \%) & RF / $\Delta$ & \multicolumn{2}{c}{All 168 (16,805 frames)} & \multicolumn{2}{c}{\textbf{Pure AR 24 (1,244 frames)}} & 4t-CPU ms/10s \\
\cmidrule(lr){4-5}\cmidrule(lr){6-7}
 & & & MSE / $R^2$ & MR-STFT SC & MSE / $R^2$ & MR-STFT SC & (RTF) \\
\midrule
\multirow{2}{*}{Framewise baselines}
 & Single-frame affine (24.6k / 0.0026\%) & $k=1,\Delta=0$ & 0.1247 / 59.9\% & 0.617 & 0.1119 / 62.8\% & 0.537 & -- \\
 & Affine + piecewise-linear ($\sim$25k) & $k=1,\Delta=0$ & 0.1199 / 61.5\% & 0.614 & 0.1079 / 64.1\% & 0.539 & -- \\
\midrule
\multirow{4}{*}{Matched 1.48M (200k)}
 & 1.48M Single-frame MLP (1.477M / 0.155\%) & $k=1,\Delta=0$ & 0.0532 / 82.9\% & 0.361 & 0.0424 / 85.9\% & 0.296 & -- \\
 & 1.48M Strict causal (1.477M / 0.155\%) & $127,\Delta=0$ & 0.0505 / 83.8\% & 0.353 & 0.0423 / 85.9\% & 0.298 & -- \\
 & 1.48M 1-frame lookahead (1.477M / 0.155\%) & $127,\Delta=+1$ & 0.0569 / 81.7\% & 0.370 & 0.0460 / 84.7\% & 0.308 & -- \\
 & 1.48M 2-frame lookahead (1.477M / 0.155\%) & $127,\Delta=+2$ & 0.0526 / 83.1\% & 0.354 & 0.0452 / 85.0\% & 0.299 & -- \\
\midrule
Deployed (full sched.)
 & \textbf{1.48M Streaming bridge} (1.477M / 0.155\%) & $\mathbf{127,\Delta=+1}$ & \textbf{0.0445 / 85.7\%} & \textbf{0.313} & \textbf{0.0375 / 87.5\%} & \textbf{0.262} & \textbf{5.45} (0.00055) \\
\midrule
\multirow{3}{*}{Minimality (200k)}
 & Small 513K (512.6k / 0.0539\%) & $127,\Delta=+1$ & 0.0607 / 80.5\% & 0.409 & 0.0521 / 82.7\% & 0.355 & 2.58 (0.00026) \\
 & Tiny 194K (194.0k / 0.0204\%) & $15,\Delta=+1$ & 0.0765 / 75.4\% & 0.491 & 0.0680 / 77.4\% & 0.431 & 1.49 (0.00015) \\
 & Micro 65K (65.1k / 0.0068\%) & $3,\Delta=+1$ & 0.1092 / 64.9\% & 0.566 & 0.0978 / 67.5\% & 0.501 & 0.86 (0.00009) \\
\midrule
\multirow{3}{*}{Data scaling (1.48M, 100k)}
 & 1\,h Subset (549 streams) & $127,\Delta=+1$ & 0.0981 / 68.5\% & 0.511 & 0.0815 / 72.9\% & 0.435 & 5.45 (0.00055) \\
 & 5\,h Subset (2,882 streams) & $127,\Delta=+1$ & 0.0722 / 76.8\% & 0.442 & 0.0595 / 80.2\% & 0.376 & 5.45 (0.00055) \\
 & 25\,h Full pool (19,842 streams) & $127,\Delta=+1$ & 0.0705 / 77.3\% & 0.439 & 0.0584 / 80.6\% & 0.377 & 5.45 (0.00055) \\
\bottomrule
\end{tabular}}
\end{table}

\section{On-device deployment case study: Qwen3-TTS + LiquidCodec}
\label{sec:stage2}

Addressing \textbf{Contribution~3}, we present a practical engineering case
study that pairs Qwen3-TTS-0.6B's multilingual generation with LiquidCodec's
fast CPU decoder beyond the strictly frozen regime of \S\ref{sec:results}. The
frozen target decoder $\Dtgt$ and all 16 embedding tables and output heads remain
untouched, while we apply practical generator-side co-optimization---4-bit
\texttt{Q4\_0} QAT, residual-predictor distillation, and quantized-code bridge
fine-tuning.

\subsection{Grouped residual prediction with an unchanged interface}
\label{sec:folding}

Once narrow-bridge stitching inherits LiquidCodec's $17.70\times$ faster
4-thread CPU decoding (Table~\ref{tab:cpu_iso}), on-device synthesis latency
becomes dominated by the generator's 15 intra-frame serial residual passes per
12.5\,Hz frame. Because deeper RVQ codebooks refine local detail with weaker
conditional coupling (cf.\ SoundStorm~\cite{soundstorm}), these serial residual
passes can be reorganized into a shorter parallel schedule.

\begin{figure}[t]
\centering
\includegraphics[width=\linewidth]{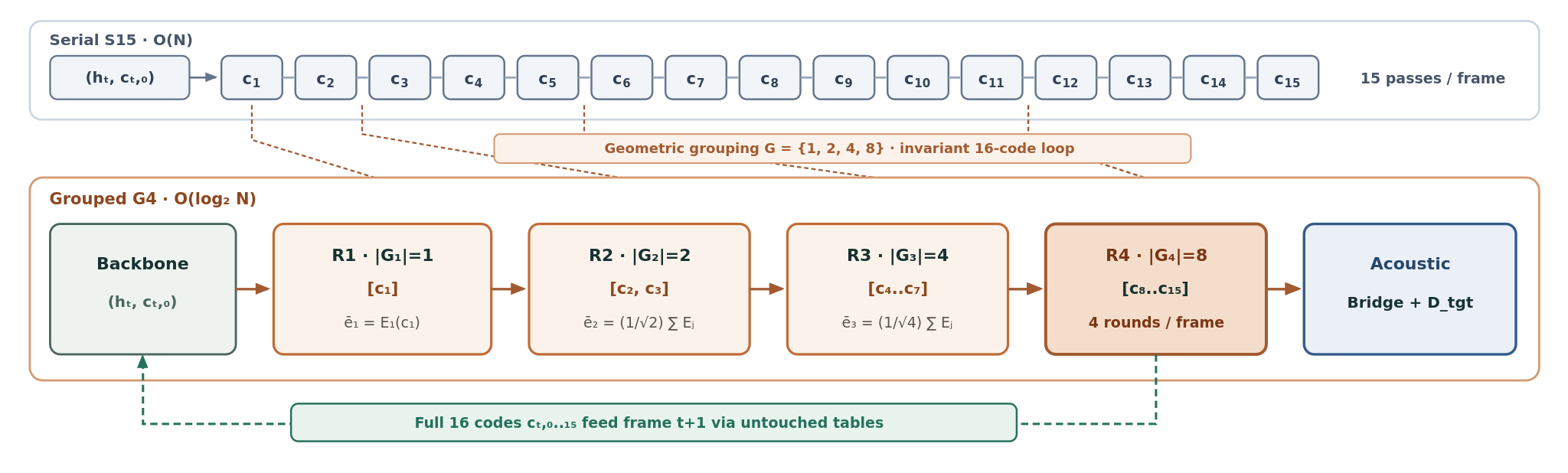}
\caption{\textbf{Grouped residual prediction with a preserved 16-codebook
inter-frame interface.} Top: 15 serial residual passes (\textsc{S15}). Bottom:
four geometrically grouped passes of sizes $\{1,2,4,8\}$ (\textsc{G4}) using
Eq.~\eqref{eq:fold}. All 16 embedding tables and output heads remain frozen.}
\label{fig:folding}
\end{figure}

Leaving the backbone outputs (hidden state and primary codebook $c_{t,0}$), all
16 input embedding tables $\{\mathbf{E}_j\}_{j=0}^{15}$, and all output heads
intact, we partition residual codebooks 1 through 15 into four geometric groups
$G_1=\{1\}$, $G_2=\{2,3\}$, $G_3=\{4,\ldots,7\}$, and $G_4=\{8,\ldots,15\}$ of
sizes $|G_g|=2^{g-1}$ ($g=1,\ldots,4$; Fig.~\ref{fig:folding}). In pass $g$,
the predictor receives the backbone prefix together with shared KV cache from
prior passes and predicts all codes in $G_g$ conditionally independently in
parallel; pass $g+1$ receives the variance-normalized group summary vector,
while the next time frame still receives the exact sum of all 16 codebook
embeddings ($j=0,\ldots,15$):
\begin{equation}
\bar{\mathbf{e}}_{t,g} = \frac{1}{\sqrt{|G_g|}}\sum_{j\in G_g}\mathbf{E}_j(c_{t,j}),
\qquad
\mathbf{z}^{\mathrm{loop}}_{t+1} = \sum_{j=0}^{15}\mathbf{E}_j(c_{t,j}).
\label{eq:fold}
\end{equation}
For $N=15$, geometric grouping reduces serial intra-frame depth from $N$ passes
to $\lceil\log_2(N+1)\rceil=4$ passes without altering the codebook vocabulary
or inter-frame feedback interface. Note that all $N$ output heads and
embeddings are still evaluated, so grouping reduces serial depth rather than
total arithmetic FLOPs, and parallel intra-group prediction approximates the
original serial factorization.

\subsection{Low-bit adaptation and configuration definitions}
\label{sec:deploymentadaptation}

We first apply straight-through-estimator (STE) quantization-aware training
(QAT) to the Talker backbone targeting \texttt{Q4\_0}. Freezing the adapted
backbone, we distill logits ($T=2.0$ KL divergence), feedback-embedding NMSE
($0.15$), and cross-entropy ($0.1$) from the full-precision 5-layer \texttt{BF16}
teacher into a 3-layer residual predictor (\texttt{hidden=1024, heads=16})
under either serial (\textsc{S15}) or grouped (\textsc{G4}) execution, and
then fine-tune the bridge on discrete codes produced by the quantized system.

In Tables~\ref{tab:stage2}, \ref{tab:suites}, and \ref{tab:matrix}:
\textsc{Qwen-Base} runs the official Qwen3-TTS-0.6B weights quantized to \texttt{Q8\_0} with its
native 12.5\,Hz decoder inside the same four-thread \texttt{OrTTS} C++/GGML
execution engine for backend parity. \textsc{Bridge-Q8 (S15)} pairs the \texttt{Q8\_0}
Talker with an unaligned 3-layer serial predictor (\textsc{S15}) and bridge + LiquidCodec, so its
$3.23\times$--$3.64\times$ speedup reflects both decoder replacement and $5\to 3$-layer
predictor reduction. \textsc{Bridge-Q4} combines a 4-bit QAT backbone with LiquidCodec;
\textsc{Raw} denotes unaligned checkpoints prior to
QAT/predictor distillation and bridge fine-tuning, while \textsc{Aligned} denotes
the adapted system. \textsc{P5-Aligned} pairs the Q4\_0 backbone with the
original 5-layer serial predictor (\textsc{P5}), whereas \textsc{S15-Aligned} and
\textsc{G4} both use the 3-layer distilled predictor (identical backbone and bridge
update). By default, bridged deployments run a lightweight repetition guard
(\texttt{thresh=24} consecutive stalled frames triggering up to \texttt{kicks=2}
logit penalties, after which stalled runs exit via loop-stop termination), whereas
\textsc{Qwen-Base} runs unguarded (\texttt{thresh=0, kicks=0}).

\subsection{Deployment suites, overlap audit, and timing protocol}
\label{sec:deploymentsetup}

Deployment evaluation spans \textbf{44 unique zero-exposure texts} (verified
zero overlap against a 3,914-utterance Stage~II training/dev text pool):
\textsc{Std-15} (5 unique texts $\times$ 3 seeds = 15 hot requests; its 6
English items comprise the \textsc{EN-6} slice, 2 unique EN texts $\times$ 3
seeds), \textsc{Zero-20} (20 unique texts encompassing the 5 \textsc{Std-15}
texts + 15 new prompts), \textsc{MultiVoice-20} (the 5 \textsc{Std-15} texts
across 4 speakers: \texttt{zh\_female\_01}, \texttt{zh\_male\_01},
\texttt{en\_female\_01}, \texttt{en\_male\_01}), and \textsc{Blind-28} (24
completely disjoint unseen texts, 28 requests total with 4 EN prompts paired
both with Anchor~A and Anchor~B). Anchor~A (\texttt{zh\_female\_01}, 5.60\,s) serves as
the default prompt unless noted. Stage II ViSQOL evaluates each delivered WAV
against a \emph{same-codes} 24\,kHz reference decoded from the exact generated
discrete codes by HF Qwen3-TTS's official 12.5\,Hz (\texttt{12Hz}) decoder (both resampled to
16\,kHz via \texttt{resample\_poly}, Appendix~\ref{app:protocols}), isolating acoustic-path distortion on identical
discrete tokens.

All systems execute on four CPU threads without GPU or NPU accelerators on
Orin NX (Tegra234; Linux ARM64, \texttt{arm64-dotprod}) and Snapdragon~8+
(SM8475; Android ARM64, \texttt{arm64-i8mm}),
with 1 warmup run followed by hot evaluation reporting median warm RTF and
time to first audio (TTFA). Table~\ref{tab:stage2} reports the default guarded configuration
(\texttt{thresh=24, kicks=2}) on bridged runs; on SM8475, unguarded re-runs show mild mobile
DVFS variance (e.g., \textsc{G4} \texttt{7.17$\times$} vs.\ \texttt{7.44$\times$}).

\subsection{Speed, stability, and uncertainty-quantified quality}
\label{sec:deploymentresults}

\begin{landscape}
\begin{table}[p]
\centering
\caption{\textbf{Deployment configurations on \textsc{Std-15} across two ARM64
platforms} (4 CPU threads, no GPU/NPU). All intelligibility, \simref{}, UTMOS,
and PQ means cover all $n=15$ hot requests per cell (including loop-stopped
failures). EOS counts give \texttt{natural/rescued/loop-stop} terminations out
of 15. $^{\dagger}$ViSQOL evaluates EOS-terminated clips ($n=12$ Orin, $n=14$
SM8475 for \textsc{S15-Raw}; $n=15$ elsewhere) against same-codes official Qwen
12.5\,Hz decodes. Paired bootstrap 95\% CIs are detailed in
Appendix~\ref{app:full} (Table~\ref{tab:ci}).}
\label{tab:stage2}
\resizebox{\linewidth}{!}{%
\begin{tabular}{@{}llrrrlrrrrr@{}}
\toprule
Processor & Configuration & Warm RTF & Speedup & TTFA (ms) & EOS (n/r/s) & EN / ZH / MIX err & \simref{} & UTMOS & PQ & ViSQOL \\
\midrule
\multirow{6}{*}{\shortstack[l]{Orin NX\\(Tegra234)}}
 & Qwen-Base (5L, Q8\_0) & 1.931 & 1.00$\times$ & -- & 15/0/0 & 1.28\% / 0.00\% / 1.33\% & 0.7389 & 3.680 & 7.56 & -- \\
 & Bridge-Q8 (S15) & 0.598 & 3.23$\times$ & 324 & 13/2/0 & 0.00\% / 0.00\% / 4.00\% & 0.6452 & 3.393 & 7.69 & 3.48 \\
 & Bridge-Q4 (S15-Raw) & 0.525 & 3.68$\times$ & 268 & 9/3/3 & 10.26\% / 0.34\% / 1.33\% & 0.5674 & 3.078 & 7.66 & 3.36$^{\dagger}$ \\
 & Bridge-Q4 (P5-Aligned, 5L) & 0.743 & 2.60$\times$ & 339 & 15/0/0 & 3.21\% / 0.34\% / 5.33\% & 0.5797 & 3.527 & 7.74 & 3.46 \\
 & \textbf{Bridge-Q4 (S15-Aligned, 3L)} & \textbf{0.524} & \textbf{3.68$\times$} & 286 & 14/1/0 & 1.28\% / \textbf{0.00\%} / 4.00\% & 0.5688 & \textbf{3.587} & \textbf{7.83} & \textbf{3.57} \\
 & \textbf{Bridge-Q4 (G4, 3L)} & \textbf{0.317} & \textbf{6.09$\times$} & \textbf{238} & 15/0/0 & \textbf{0.00\%} / \textbf{0.00\%} / 2.67\% & 0.5615 & 3.344 & 7.77 & 3.35 \\
\midrule
\multirow{6}{*}{\shortstack[l]{Snapdragon 8+\\(SM8475)}}
 & Qwen-Base (5L, Q8\_0) & 2.292 & 1.00$\times$ & -- & 15/0/0 & 2.56\% / 0.67\% / 0.00\% & 0.7334 & 3.686 & 7.51 & -- \\
 & Bridge-Q8 (S15) & 0.629 & 3.64$\times$ & 336 & 14/1/0 & 1.28\% / 0.00\% / 5.33\% & 0.6405 & 3.395 & 7.74 & 3.52 \\
 & Bridge-Q4 (S15-Raw) & 0.589 & 3.89$\times$ & 311 & 14/0/1 & 0.00\% / 0.67\% / 2.67\% & 0.5931 & 2.967 & 7.57 & 3.27$^{\dagger}$ \\
 & Bridge-Q4 (P5-Aligned, 5L) & 0.803 & 2.85$\times$ & 366 & 15/0/0 & 0.64\% / \textbf{0.00\%} / \textbf{0.00\%} & 0.5911 & 3.606 & 7.76 & 3.50 \\
 & \textbf{Bridge-Q4 (S15-Aligned, 3L)} & \textbf{0.534} & \textbf{4.29$\times$} & 259 & 15/0/0 & 1.28\% / 0.34\% / 1.33\% & 0.5579 & \textbf{3.652} & \textbf{7.85} & \textbf{3.64} \\
 & \textbf{Bridge-Q4 (G4, 3L)} & \textbf{0.308} & \textbf{7.44$\times$} & \textbf{218} & 15/0/0 & \textbf{0.00\%} / \textbf{0.00\%} / \textbf{0.00\%} & 0.5413 & 3.301 & 7.79 & 3.34 \\
\bottomrule
\end{tabular}}
\end{table}
\end{landscape}

\paragraph{Joint adaptation recovers quality and stability without losing speed.}
Across all $n=15$ requests on \textsc{Std-15} (Table~\ref{tab:stage2}), aligning QAT, predictor
distillation, and quantized-code bridge tuning (\textsc{S15-Raw}\ra
\textsc{S15-Aligned}) eliminates all loop-stop failures ($3/15\to 0/15$ and EN WER
$10.26\%\to 1.28\%$ on Orin~NX) and restores UTMOS by \textbf{+0.51} on Orin~NX
($3.078\to 3.587$) and \textbf{+0.69} on Snapdragon~8+ ($2.967\to 3.652$; full
95\% bootstrap CIs in Table~\ref{tab:ci}), reaching ViSQOL 3.57--3.64 and
Audiobox~PQ 7.83--7.85 while running 1.4--1.5$\times$ faster than 5-layer
\textsc{P5-Aligned}.

\paragraph{Grouped residual prediction accelerates execution with bounded
quality trade-offs.}
Relative to \textsc{S15-Aligned}, geometric 4-group folding (\textsc{G4}) adds
a further $1.65\times$--$1.73\times$ speedup---achieving \textbf{$6.09\times$ /
$7.44\times$} end-to-end acceleration over \textsc{Qwen-Base} (warm RTF
\textbf{0.317 / 0.308}; 0\% EN/ZH error on \textsc{Std-15}; Table~\ref{tab:stage2})
at a moderate UTMOS trade-off ($-0.24$ on Orin~NX, $-0.35$ on Snapdragon~8+).
Importantly, \simref{} differences between \textsc{S15-Aligned} and \textsc{G4}
fall inside sampling noise (95\% CIs cross zero on both devices); the larger
absolute native-vs-adapted gap reflects Anchor-A speaker binding in Stage~II
rather than four-speaker Stage~I prompts.

\paragraph{Bit-exact bridge gains.}
Holding all discrete generated tokens bit-exact across 48 runs
(\textsc{Zero-20} + \textsc{Blind-28}), swapping in the aligned temporal bridge
alone raises same-codes ViSQOL by +0.061 on \textsc{Zero-20} and +0.078 on
\textsc{Blind-28}.

\paragraph{$3\times 2$ same-codes factorial isolation: decoder swap vs.\ geometric folding.}
To isolate whether Stage~II's timbre shift comes from decoder replacement or
from geometric folding, we feed identical on-device discrete codes
(\texttt{codes.i32}) produced by \textsc{P5-Aligned}, \textsc{S15-Aligned}, and
\textsc{G4} across all 63 hot evaluation utterances (\textsc{Std-15} +
\textsc{Zero-20} + \textsc{Blind-28}) into either the frozen official Qwen
12.5\,Hz native decoder (\texttt{Qwen-Native-12Hz}) or \texttt{LiquidCodec-Bridge}.
Table~\ref{tab:factorial} (with 10,000-resample paired bootstrap CIs) separates
two orthogonal effects:
First, \textbf{nearly the entire speaker-similarity change comes from replacing
the decoder rather than geometric folding}: swapping in \texttt{LiquidCodec-Bridge}
on bit-exact codes lowers \simref{} uniformly by $\sim$0.09--0.11 across all
three generators (\texttt{SIM-nat} 0.821--0.843) and lowers UTMOS by 0.39--0.55,
while consistently raising Audiobox~PQ (+0.11--0.12) and CE (+0.26--0.32).
Second, \textbf{4-group geometric folding (\textsc{S15-Aligned}\ra\textsc{G4})
incurs no statistically significant speaker-similarity loss under either decoder}: paired
\simref{} CIs cross zero under both \texttt{Qwen-Native-12Hz} (+0.004) and
\texttt{LiquidCodec-Bridge} ($-0.011$), preserving intelligibility (0/0/0\%
EN/ZH/MIX on \textsc{Std-15} natively) at a bounded UTMOS cost ($-0.34$
native; $-0.26$ stitched). Distilling from 5 to 3 layers under the native
decoder also preserves predicted naturalness (UTMOS 3.996 \ra 4.126).

\begin{table}[t]
\centering
\caption{\textbf{Stage~II bit-exact $3\times 2$ same-codes factorial isolation
(Orin~NX pooled across all 3 suites, $n=63$ hot runs).} Identical discrete
\texttt{codes.i32} trajectories produced on-device are decoded by the official
Qwen 12.5\,Hz native decoder versus \texttt{LiquidCodec-Bridge}. The
\textsc{Std-15} slice ($n=15$) exhibits consistent effect directions.}
\label{tab:factorial}
\resizebox{\linewidth}{!}{%
\begin{tabular}{@{}llccccc@{}}
\toprule
Generator & Decoder & EN/ZH/MIX (\%) & \simref{} & \texttt{SIM-nat} & UTMOS & PQ / CE \\
\midrule
P5-Aligned (5L) & Qwen-Native-12Hz & 0.91/0.31/0.96 & 0.672 & 1.000 & 3.996 & 7.62 / 5.43 \\
P5-Aligned (5L) & LiquidCodec-Bridge & 1.64/0.63/2.55 & 0.573 & 0.821 & 3.602 & 7.73 / 5.74 \\
\midrule
S15-Aligned (3L) & Qwen-Native-12Hz & 0.73/0.42/2.55 & 0.655 & 1.000 & 4.126 & 7.66 / 5.55 \\
S15-Aligned (3L) & LiquidCodec-Bridge & 0.91/0.31/2.55 & 0.565 & 0.842 & 3.575 & 7.77 / 5.81 \\
\midrule
G4 (3L) & Qwen-Native-12Hz & 0.73/0.42/0.96 & 0.659 & 1.000 & 3.787 & 7.62 / 5.39 \\
G4 (3L) & LiquidCodec-Bridge & 1.09/0.63/2.23 & 0.554 & 0.843 & 3.319 & 7.74 / 5.71 \\
\bottomrule
\end{tabular}}
\end{table}

\begin{figure}[t]
\centering
\includegraphics[width=\linewidth]{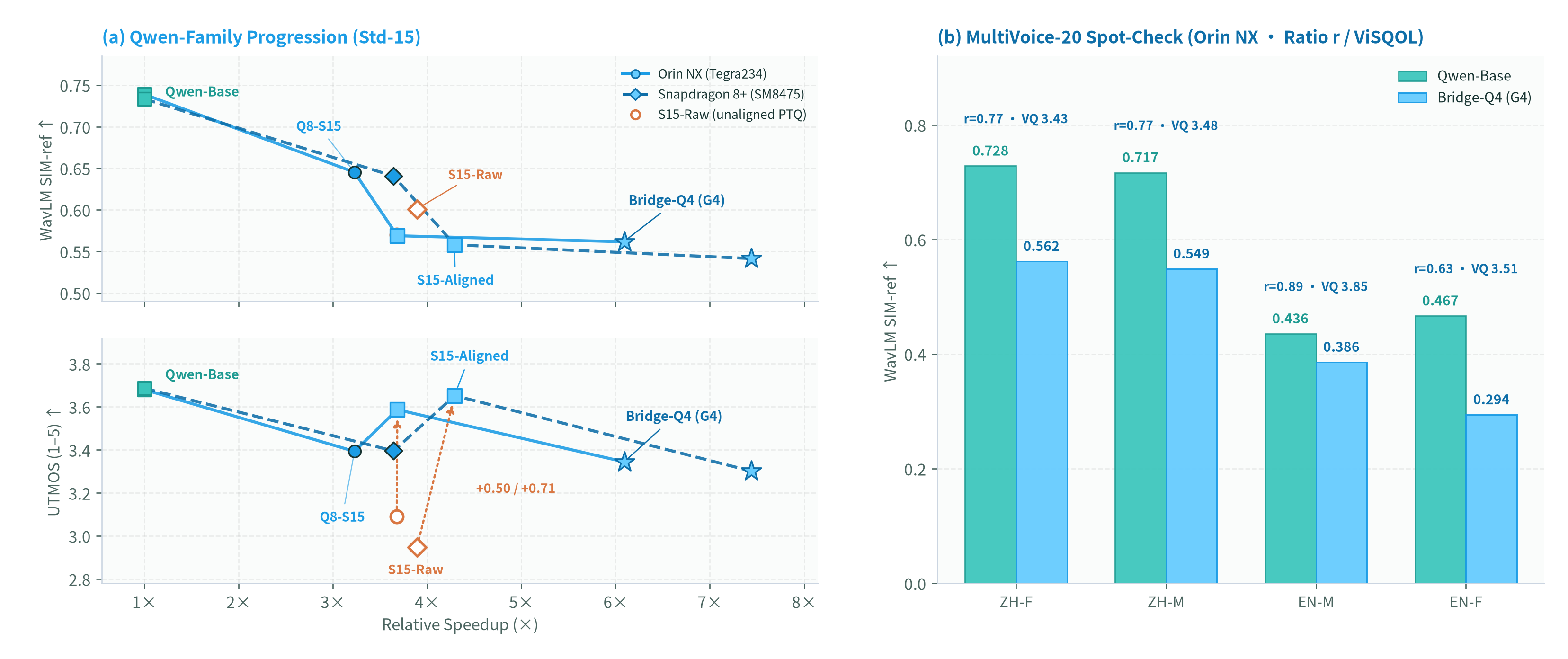}
\caption{\textbf{Qwen-family deployment trade-offs and \textsc{MultiVoice-20}
spot-check.} (a)~Speedup vs.\ WavLM \simref{} and UTMOS on Orin NX (solid) and
Snapdragon~8+ (dashed); dotted arrows denote QAT + distillation + bridge
alignment (+0.51 / +0.69 UTMOS). (b)~\textsc{MultiVoice-20} (4 speakers
$\times$ 5 utterances, Orin NX): raw \simref{}, similarity ratio
$r = \mathrm{SIM}_{\mathrm{G4}} / \mathrm{SIM}_{\mathrm{Qwen}}$ ($0.63$--$0.89$),
and same-codes ViSQOL (3.43--3.85; mean 3.57). Per-speaker ratios appear in
Appendix~\ref{app:full}.}
\label{fig:qwenfamily}
\end{figure}

Fig.~\ref{fig:qwenfamily}(b) and Appendix~\ref{app:full} detail
\textsc{MultiVoice-20} across four speakers (similarity ratios
$r = \mathrm{SIM}_{\mathrm{G4}} / \mathrm{SIM}_{\mathrm{Qwen}} \in [0.631,
0.886]$; same-codes ViSQOL 3.43--3.85). Appendix~\ref{app:external} benchmarks
our operating points against nine external CPU systems, re-measuring
\texttt{Kokoro-82M} on Orin~NX in matched offline whole-utterance mode and
auditing \texttt{MOSS-TTS-Nano}'s early EOS on one Orin seed.

\section{Discussion and limitations}
\label{sec:discussion}

\paragraph{Why narrow stitching works---and when it stops.}
Seen alongside PRH~\cite{prh} and Plato's Key~\cite{platoskey}, our results
indicate that representational convergence across independently trained
models extends into \emph{free-running generative speech}. An ultra-narrow
learned bridge of under 0.16\% parameters allows a frozen generator to adopt an
external frozen decoder's acoustic or computational strengths whenever the
source cut exposes locally fused acoustic structure. At the same time, our
negative probes (\texttt{Spark} speaker decoupling, \texttt{VoxCPM2} coarse VAE
patches, small-pool scratch overfitting, and \texttt{Qwen\ra Vocos} fidelity
drop) underscore that local alignability depends strongly on source--target
representation geometry; likewise, the frame-synchronized 1.48M trajectory scaling and
low-data 1--5\,h curve established in our \texttt{Qwen3-TTS\ra LiquidCodec}
case study serve as concrete mechanistic evidence rather than a claimed
architecture-invariant constant.

\paragraph{Limitations and future directions.}
First, our acoustic evaluations rely on automated full-reference and
reference-free judges with paired bootstrap CIs rather than formal human
MOS/ABX listening tests. Second, timing benchmarks target ARM64 CPUs and
isolated 4-thread x86\_64 execution rather than GPU/NPU accelerators. Third,
while our \texttt{Qwen3-TTS + LiquidCodec} deployment case study isolates
decoder replacement from \textsc{S15}/\textsc{G4} folding across 63 same-codes
runs (Table~\ref{tab:factorial}), generalizing this ``stitch-then-optimize''
workflow---pairing narrow cross-medium bridges with generator-side
co-optimization such as quantization, distillation, or parallel residual
schedules---to other multi-codebook architectures and hardware accelerators, as
well as designing speaker-preserving narrow interfaces and omni-modal
speech--text or audio--video bridges, remains an open direction for future
work.

\section{Conclusion}
\label{sec:conclusion}

We asked whether a frozen pretrained speech generator can change its acoustic
medium through a $\sim$0.1\% learned bridge into an independently pretrained,
frozen neural acoustic decoder. Across eight tested pairings of six generators
and three frozen decoders spanning three decoding paradigms, narrow cross-medium composition enables frozen models to share and
inherit complementary capabilities at minimal adaptation cost, governed by both
positive enablers (deep fused taps and warm-start adaptation) and structural
limits (early speaker decoupling and coarse temporal compression). In a
controlled \texttt{Qwen3-TTS\ra LiquidCodec} mechanistic and deployment study,
this narrow interface converges from 1--5\,h of data, operates with one-frame
lookahead ($\Delta=+1$), inherits a $17.7\times$ CPU decoding speedup at $<2\%$
bridge overhead, and anchors a downstream co-optimized pipeline reaching
$6.1\times$--$7.4\times$ ARM64 CPU speedups---pointing toward modular speech
and omni-modal systems composed cleanly from frozen foundation components.

\section*{Author contributions}
Shengjie Chen led the methodology, experiments, and manuscript writing.
Bohan Li contributed to conceptual framing, structural revision, and reviewing
and editing the manuscript.

\section*{Open-source release and artifacts}
Our primary open-source repository is hosted at
\url{https://www.modelscope.cn/models/OrientLuna/OrTTS-Qwen3-LFM-0.6B}.
An initial release is already publicly available; the complete open-source
package---including full checkpoints, training and evaluation code, standardized
data and evaluation protocols, audio listening panels, and a detailed technical
report---is coming soon in the same repository.

\appendix
\section{Implementation, Data Split, and Timing Protocols}
\label{app:protocols}

\paragraph{Training pool, 168-clip split, and matched optimization schedules.}
The \texttt{Qwen3-TTS-0.6B\ra LiquidCodec} training pool contains
19,842 streams (1,127,568 frames; 25.06\,h; 35 voices): 19,095 re-encoded
streams plus 747 free-running native AR streams (497 legacy native + 125
3-layer \textsc{S15} + 125 5-layer \textsc{P5}). The held-out 168-clip dev set
(16,805 frames; 0.37\,h; 20 voices) comprises 144 re-encoded clips (15,561 frames)
and 24 pure-AR clips (12 \textsc{S15} + 12 \textsc{P5}, 1,244 frames).
All Table~\ref{tab:context} ablations initialize from the same training statistics
and optimize coordinate Huber loss ($\delta=1.0$, normalized by $0.25\times$ the
FSQ quantization interval, weight decay $0.0$, gradient clip $1.0$, AdamW, cosine
decay with 500-step linear warmup): the 200k-clip ablations (\S\ref{sec:context}
and parameter-minimality sweep) run 12,500 steps at batch size 16 ($\mathrm{lr}=3\times 10^{-4}\to 3\times 10^{-5}$),
and the 100k-clip data-scaling sweep (1\,h, 5\,h, 25\,h) runs 12,500 steps at
batch size 8 ($\mathrm{lr}=2\times 10^{-4}\to 2\times 10^{-5}$). The deployed
full-schedule 1.48M streaming bridge extends from a waveform + coordinate
warm-start through curriculum stages to 100k steps at $\mathrm{lr}=10^{-4}$.

\paragraph{Endpoint and bridge parameter counts.}
\texttt{Qwen3-TTS-0.6B} Talker has \texttt{914,643,008} parameters (\texttt{speech\_tokenizer} =
\texttt{170,557,441}, native ConvNet \texttt{decoder} = \texttt{114,323,137}). \texttt{LiquidCodec} totals
\texttt{73,557,810} parameters, of which \texttt{decoder + from\_quantizer} is \texttt{36,357,250}.
Combined frozen inference endpoints for Qwen\ra LiquidCodec total
\texttt{951,000,258} ($\approx 951.0\text{M}$). Stage I bridge checkpoints contain:
Qwen\ra Liquid \texttt{1,476,656} (standard) down to \texttt{65,120} (\texttt{micro\_65k}),
Qwen\ra Mimi \texttt{1,714,688}, Qwen\ra Vocos \texttt{474,464}, ZipVoice\ra Liquid
\texttt{334,384}, CosyVoice\ra Liquid \texttt{156,720}, Audio8\ra Liquid \texttt{154,352},
VoxCPM2\ra Liquid \texttt{148,512}, Spark shallow \texttt{892,336} and pre-head \texttt{129,376}.

\begin{table}[h]
\centering\small
\caption{\textbf{Isolated 4-thread CPU decoder-path timing breakdown} (125-frame,
10.0\,s synthetic inputs @ 12.5\,Hz; x86\_64 workstation cores 8--15; PyTorch
2.11.0+cu130 FP32; median over 10--30 runs after warmup; stitched totals sum
independently timed bridge and decoder medians excluding codebook lookup).}
\label{tab:cpu_iso}
\resizebox{\linewidth}{!}{%
\begin{tabular}{@{}lrrrr@{}}
\toprule
Path / Component & Params & Latency (ms / 10\,s) & RTF & Speedup (bridge share) \\
\midrule
Frozen Qwen native ConvNet decoder & 114.3M & 4,843.67 & 0.48437 & 1.00$\times$ \\
Frozen LiquidCodec decoder & 36.4M & 268.28 & 0.02683 & 18.05$\times$ \\
\midrule
Stitched: \texttt{Micro 65K} + LiquidCodec & 65.1k + 36.4M & 0.86 + 268.28 = 269.14 & 0.02691 & 18.00$\times$ (bridge 0.32\%) \\
Stitched: \texttt{Tiny 194K} + LiquidCodec & 194.0k + 36.4M & 1.49 + 268.28 = 269.77 & 0.02698 & 17.95$\times$ (bridge 0.55\%) \\
Stitched: \texttt{Small 513K} + LiquidCodec & 512.6k + 36.4M & 2.58 + 268.28 = 270.86 & 0.02709 & 17.88$\times$ (bridge 0.95\%) \\
Stitched: \texttt{Std 1.48M} + LiquidCodec & 1.48M + 36.4M & 5.45 + 268.28 = 273.73 & 0.02737 & \textbf{17.70$\times$} (bridge 1.99\%) \\
\bottomrule
\end{tabular}}
\end{table}

\paragraph{Reference anchors.}
Primary prompt Anchor~A (\texttt{zh\_female\_01}, 5.60\,s Mandarin female); Anchor~B
(\texttt{en\_female\_01}, 4.83\,s English female, used for unified 15 EN Stage I probes
and VoxMel-0.3B); \textsc{MultiVoice-20} additionally pairs \texttt{zh\_male\_01}
(4.14\,s) and \texttt{en\_male\_01}.

\section{Deployment Suites, Uncertainty, and Controlled Ablations}
\label{app:full}

\paragraph{Bit-exact 48-run bridge swap.}
Across 48 runs with 100\% bit-identical \texttt{codes\_sha256}
(\textsc{Zero-20} + \textsc{Blind-28}), swapping in the aligned bridge increases
same-codes ViSQOL by $+0.0610$ ($3.1859\to 3.2469$) and $+0.0782$
($3.2704\to 3.3486$).

\paragraph{\textsc{MultiVoice-20} per-speaker ratios.}
On Orin NX (5 texts/speaker), the similarity ratio
$r=\mathrm{SIM}_{\mathrm{G4}}/\mathrm{SIM}_{\mathrm{Qwen}}$ is 0.771
(\texttt{zh\_female\_01}), 0.766 (\texttt{zh\_male\_01}), 0.886
(\texttt{en\_male\_01}), and 0.631 (\texttt{en\_female\_01}).

\begin{landscape}
\begin{table}[p]
\centering
\caption{\textbf{Three-suite breakdown} across \textsc{Std-15},
\textsc{Zero-20}, and \textsc{Blind-28} for aligned 4-bit configurations.
Across the three suites on Orin~NX, MIX token denominators are 75, 96, and 143
(314 pooled tokens, matching Table~\ref{tab:factorial}).}
\label{tab:suites}
\resizebox{\linewidth}{!}{%
\begin{tabular}{@{}lllrrrrrrrrr@{}}
\toprule
Processor & Suite (unique texts) & Configuration & TTFA (ms) & Warm RTF & EN WER & ZH CER & MIX MER & \simref{} & UTMOS & PQ & ViSQOL \\
\midrule
\multirow{9}{*}{\shortstack[l]{Orin NX\\(Tegra234)}}
 & \multirow{3}{*}{Std-15 (5)} & P5-Aligned (5L) & 339 & 0.743 & 3.21\% & 0.34\% & 5.33\% & 0.580 & 3.527 & 7.74 & 3.46 \\
 & & S15-Aligned (3L) & 286 & 0.524 & 1.28\% & 0.00\% & 4.00\% & 0.569 & 3.587 & 7.83 & 3.57 \\
 & & G4 (3L) & 238 & 0.317 & 0.00\% & 0.00\% & 2.67\% & 0.562 & 3.344 & 7.77 & 3.35 \\
\cmidrule(l){2-12}
 & \multirow{3}{*}{Zero-20 (20)} & P5-Aligned (5L) & 309 & 0.734 & 2.13\% & 1.08\% & 2.08\% & 0.601 & 3.551 & 7.72 & 3.41 \\
 & & S15-Aligned (3L) & 258 & 0.526 & 1.06\% & 0.54\% & 2.08\% & 0.582 & 3.480 & 7.77 & 3.45 \\
 & & G4 (3L) & 209 & 0.316 & 2.66\% & 0.81\% & 2.08\% & 0.574 & 3.226 & 7.74 & 3.28 \\
\cmidrule(l){2-12}
 & \multirow{3}{*}{Blind-28 (24)} & P5-Aligned (5L) & 317 & 0.736 & 0.00\% & 0.35\% & 1.40\% & 0.549 & 3.679 & 7.73 & 3.46 \\
 & & S15-Aligned (3L) & 266 & 0.525 & 0.49\% & 0.35\% & 2.10\% & 0.551 & 3.636 & 7.72 & 3.54 \\
 & & G4 (3L) & 216 & 0.316 & 0.49\% & 1.05\% & 2.10\% & 0.535 & 3.372 & 7.73 & 3.40 \\
\midrule
\multirow{9}{*}{\shortstack[l]{Snapdragon 8+\\(SM8475)}}
 & \multirow{3}{*}{Std-15 (5)} & P5-Aligned (5L) & 366 & 0.803 & 0.64\% & 0.00\% & 0.00\% & 0.591 & 3.606 & 7.76 & 3.50 \\
 & & S15-Aligned (3L) & 259 & 0.534 & 1.28\% & 0.34\% & 1.33\% & 0.558 & 3.652 & 7.85 & 3.64 \\
 & & G4 (3L) & 218 & 0.308 & 0.00\% & 0.00\% & 0.00\% & 0.541 & 3.301 & 7.79 & 3.34 \\
\cmidrule(l){2-12}
 & \multirow{3}{*}{Zero-20 (20)} & P5-Aligned (5L) & 335 & 0.803 & 1.06\% & 0.54\% & 0.00\% & 0.605 & 3.519 & 7.70 & 3.36 \\
 & & S15-Aligned (3L) & 282 & 0.600 & 1.06\% & 0.54\% & 0.00\% & 0.571 & 3.647 & 7.80 & 3.44 \\
 & & G4 (3L) & 216 & 0.319 & 2.13\% & 0.54\% & 0.00\% & 0.578 & 3.210 & 7.72 & 3.23 \\
\cmidrule(l){2-12}
 & \multirow{3}{*}{Blind-28 (24)} & P5-Aligned (5L) & 334 & 0.793 & 0.00\% & 0.35\% & 2.10\% & 0.551 & 3.689 & 7.75 & 3.51 \\
 & & S15-Aligned (3L) & 290 & 0.602 & 0.00\% & 0.70\% & 2.10\% & 0.550 & 3.699 & 7.76 & 3.60 \\
 & & G4 (3L) & 235 & 0.364 & 0.49\% & 0.70\% & 2.10\% & 0.535 & 3.333 & 7.75 & 3.30 \\
\bottomrule
\end{tabular}}
\end{table}
\end{landscape}

\begin{table}[t]
\centering
\caption{\textbf{Paired bootstrap 95\% confidence intervals ($B=10,000$ resamples).}
Covers key Stage~II transitions on \textsc{Std-15} ($n=15$) and the pooled
$3\times 2$ same-codes factorial ($n=63$, Orin~NX). All intervals use a single
canonical script (\texttt{seed=20261130}).}
\label{tab:ci}
\small
\resizebox{\linewidth}{!}{%
\begin{tabular}{@{}lllll@{}}
\toprule
Comparison / Contrast & Scope ($n$) & $\Delta$\,UTMOS [95\% CI] & $\Delta$\,\simref{} [95\% CI] & $\Delta$\,PQ [95\% CI] \\
\midrule
\textsc{S15-Raw} \ra \textsc{S15-Aligned} (Orin~NX) & Std-15 (15) & $+0.509$ [$+0.309, +0.703$] & $+0.001$ [$-0.024, +0.023$] & -- \\
\textsc{S15-Raw} \ra \textsc{S15-Aligned} (SM8475) & Std-15 (15) & $+0.685$ [$+0.531, +0.830$] & $-0.035$ [$-0.066, -0.006$] & -- \\
\textsc{S15-Aligned} \ra \textsc{G4} (Orin~NX) & Std-15 (15) & $-0.243$ [$-0.458, -0.036$] & $-0.007$ [$-0.041, +0.026$] & $-0.063$ [$-0.169, +0.033$] \\
\textsc{S15-Aligned} \ra \textsc{G4} (SM8475) & Std-15 (15) & $-0.351$ [$-0.485, -0.223$] & $-0.017$ [$-0.043, +0.010$] & -- \\
\midrule
Decoder swap: P5-Aligned (Bridge $-$ Native) & Pooled (63) & $-0.394$ [$-0.467, -0.323$] & $-0.099$ [$-0.112, -0.087$] & $+0.111$ [$+0.083, +0.141$] \\
Decoder swap: S15-Aligned (Bridge $-$ Native) & Pooled (63) & $-0.551$ [$-0.629, -0.473$] & $-0.089$ [$-0.102, -0.077$] & $+0.105$ [$+0.076, +0.136$] \\
Decoder swap: G4 (Bridge $-$ Native) & Pooled (63) & $-0.468$ [$-0.542, -0.397$] & $-0.105$ [$-0.118, -0.092$] & $+0.122$ [$+0.082, +0.163$] \\
Folding: S15 \ra G4 (Qwen-Native-12Hz) & Pooled (63) & $-0.339$ [$-0.410, -0.269$] & $+0.004$ [$-0.010, +0.019$] & $-0.040$ [$-0.108, +0.025$] \\
Folding: S15 \ra G4 (LiquidCodec-Bridge) & Pooled (63) & $-0.256$ [$-0.361, -0.146$] & $-0.011$ [$-0.030, +0.006$] & $-0.023$ [$-0.073, +0.024$] \\
\bottomrule
\end{tabular}}
\end{table}

\section{External CPU Operating-Point Matrix and Anomaly Root Causes}
\label{app:external}
\label{sec:positioning}

\begin{figure}[t]
\centering
\includegraphics[width=\linewidth]{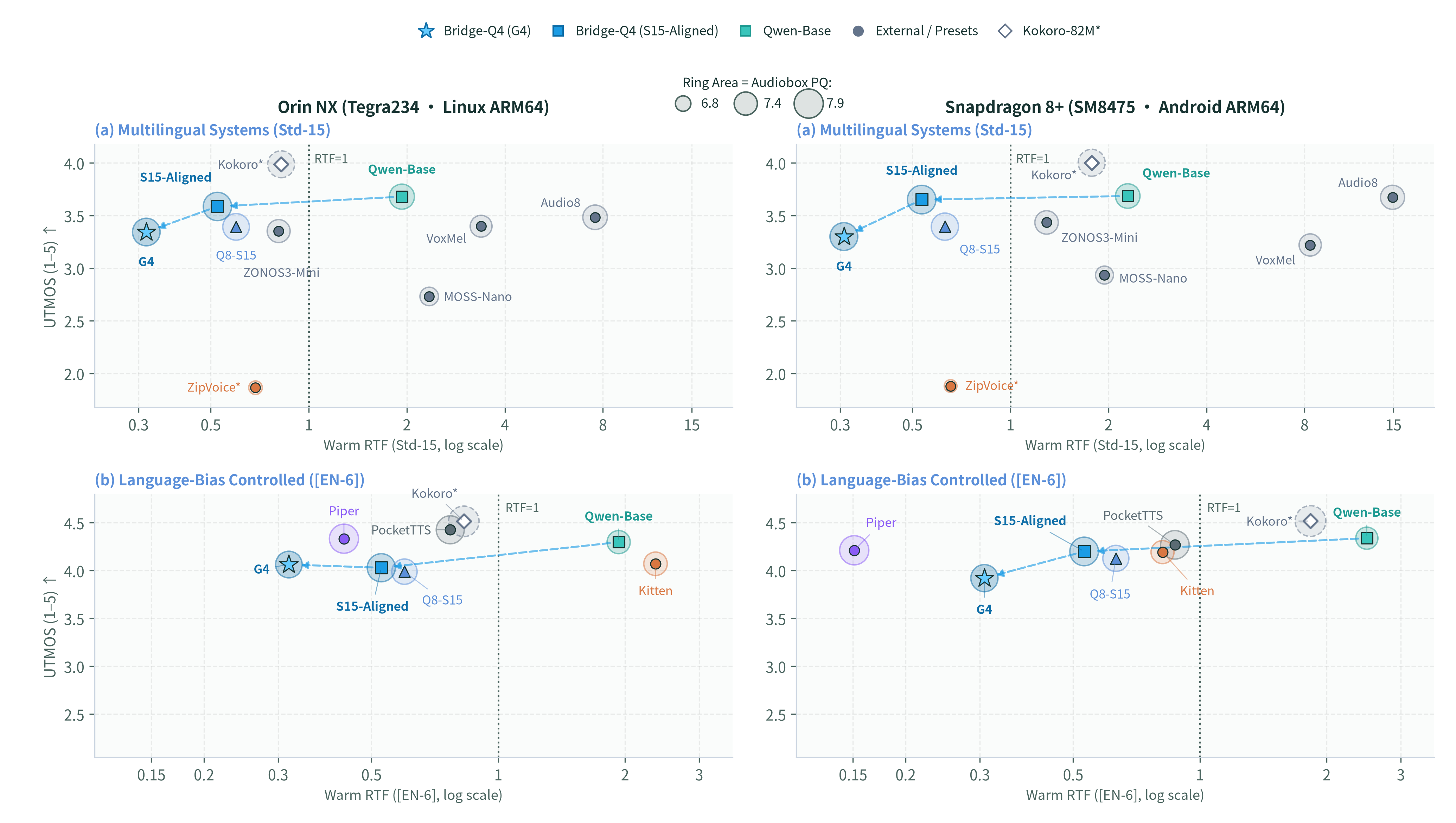}
\caption{\textbf{Dual-platform 4-thread CPU speed and predicted quality.}
Left: Orin NX (Linux ARM64); right: Snapdragon~8+ (Android ARM64).
(a)~Multilingual systems on \textsc{Std-15} (\texttt{Kokoro-82M*} under matched
offline whole-utterance mode \texttt{chunks=1} on both SoCs; \texttt{ZipVoice*}
evaluated on its supported EN--ZH subset excluding unsupported MIX prompts); ring area encodes
Audiobox PQ.
(b)~English comparison on \textsc{EN-6} (6 EN hot requests from \textsc{Std-15})
vs.\ preset-voice baselines, where \texttt{Kokoro-82M*} plots the matched offline
\textsc{EN-6} slice (values in Table~\ref{tab:matrix}).}
\label{fig:landscape}
\end{figure}

Figure~\ref{fig:landscape} and Table~\ref{tab:matrix} compare the adapted Qwen
configurations against nine external CPU baselines on 4 CPU threads. Raw
request-log audits and matched protocol re-benchmarking resolve both
cross-platform discrepancies:
\begin{itemize}
\item \textbf{\texttt{Kokoro-82M (v1.1-zh)} mode unification (streaming 2.25 \ra
offline 3.99):} The initial Orin~NX vs.\ SM8475 gap (UTMOS 2.25 vs.\ 4.00)
reflected an execution-mode mismatch rather than hardware---Orin~NX initially ran
in \emph{streaming chunked mode} (\texttt{streaming=1, chunks=23--103}, degrading
Mandarin UTMOS to 1.40--1.42), whereas SM8475 ran offline whole-utterance
(\texttt{chunks=1}). Re-running Orin~NX in matched offline whole-utterance mode
(\texttt{stream=0, chunks=1}, identical \textsc{Std-15} prompts and seeds) yields
\textbf{RTF 0.822}, EN/ZH/MIX \textbf{0/1.0/28.0\%}, PQ/CE \textbf{7.71/6.10},
and UTMOS \textbf{3.99} (ZH 3.62, EN 4.51, MIX 3.68), matching SM8475 offline
quality (PQ/CE 7.71/6.11, UTMOS 4.00, EN/ZH/MIX 0/1.0/28.0\%). Both
Table~\ref{tab:matrix} and Figure~\ref{fig:landscape} report the unified offline
protocol.
\item \textbf{\texttt{MOSS-TTS-Nano (100M bf16)} EN WER (14.7\% vs.\ 0.0\%):}
On Orin NX, one seed of the 39-word long English prompt terminated
early at 8.32\,s (vs.\ 18.8--21.4\,s on the other two seeds), contributing 19/39
deletion edits alongside 4 minor lexical edits across those two seeds ($23/156 = 14.74\%$
aggregate). On SM8475, all three seeds completed cleanly with 0 edits.
\end{itemize}

\begin{landscape}
\begin{table}[p]
\centering
\caption{\textbf{Full dual-platform CPU system comparison matrix} (4 CPU threads).
Multilingual rows use \textsc{Std-15} (\texttt{Kokoro-82M} unified under
offline whole-utterance \texttt{stream=0, chunks=1} on both SoCs); English
preset rows use preset prompts.
\textsc{EN-6} slice (RTF / UTMOS / PQ): Orin NX \textsc{S15-Aligned}
0.527 / 4.03 / 7.81, \textsc{G4} 0.318 / 4.06 / 7.69, \texttt{Kokoro}
0.828 / 4.51 / 8.03; Snapdragon~8+ \textsc{S15-Aligned} 0.531 / 4.20 / 7.86,
\textsc{G4} 0.308 / 3.92 / 7.73, \texttt{Kokoro} 1.831 / 4.52 / 8.04.}
\label{tab:matrix}
\resizebox{\linewidth}{!}{%
\begin{tabular}{@{}llrlll rlll@{}}
\toprule
 & & \multicolumn{4}{c}{Orin NX (Tegra234, Linux)} & \multicolumn{4}{c}{Snapdragon 8+ (SM8475, Android)} \\
\cmidrule(lr){3-6}\cmidrule(lr){7-10}
Configuration & Ref / langs & RTF & EN/ZH/MIX & PQ/CE & UTMOS (SIM) & RTF & EN/ZH/MIX & PQ/CE & UTMOS (SIM) \\
\midrule
Qwen-Base (12.5\,Hz Q8\_0) & A / multi & 1.931 & 1.3/0/1.3 & 7.56/5.28 & 3.68 (.739) & 2.292 & 2.6/0.7/0 & 7.51/5.25 & 3.69 (.733) \\
Bridge-Q8 (S15) & A / multi & 0.598 & 0/0/4.0 & 7.69/5.70 & 3.39 (.645) & 0.629 & 1.3/0/5.3 & 7.74/5.73 & 3.40 (.641) \\
Bridge-Q4 (S15-Raw) & A / multi & 0.525 & 10.3/0.3/1.3 & 7.66/5.39 & 3.08 (.567) & 0.589 & 0/0.7/2.7 & 7.57/5.42 & 2.97 (.593) \\
Bridge-Q4 (P5-Aligned) & A / multi & 0.743 & 3.2/0.3/5.3 & 7.74/5.81 & 3.53 (.580) & 0.803 & 0.6/0/0 & 7.76/5.81 & 3.61 (.591) \\
\textbf{Bridge-Q4 (S15-Aligned)} & A / multi & \textbf{0.524} & 1.3/0/4.0 & \textbf{7.83/5.91} & \textbf{3.59} (.569) & \textbf{0.534} & 1.3/0.3/1.3 & \textbf{7.85/5.94} & \textbf{3.65} (.558) \\
\textbf{Bridge-Q4 (G4)} & A / multi & \textbf{0.317} & \textbf{0/0/2.7} & 7.77/5.80 & 3.34 (.562) & \textbf{0.308} & \textbf{0/0/0} & 7.79/5.74 & 3.30 (.541) \\
\midrule
ZONOS3-Mini~\cite{zonos} (GGUF, ZAC-keep2) & A / multi & 0.808 & 0.6/0.3/0 & 7.38/5.14 & 3.35 & 1.291 & 0/0/0 & 7.42/5.43 & 3.44 \\
ZipVoice-Distill~\cite{zipvoice} & A / multi & 0.686 & 24.8/0.3/-- & 6.66/4.66 & 1.86 & 0.655 & 22.9/0.3/-- & 6.59/4.74 & 1.88 \\
Audio8-TTS-Preview~\cite{audio8} & A / multi & 7.569 & 0/0/0 & 7.51/5.30 & 3.48 & 14.901 & 0/1.0/0 & 7.48/5.27 & 3.67 \\
VoxMel-0.3B~\cite{voxmel} & B / multi & 3.381 & 0/0/0 & 7.30/5.81 & 3.40 & 8.325 & 0/1.0/4.0 & 7.33/5.86 & 3.22 \\
MOSS-TTS-Nano~\cite{mossnano} (100M bf16) & A / multi & 2.343 & 14.7/1.0/1.3 & 7.04/4.93 & 2.73 & 1.944 & 0/0/0 & 7.00/4.98 & 2.94 \\
Kokoro-82M~\cite{kokoro} (v1.1-zh) & preset / multi & 0.822 & 0/1.0/28.0 & 7.71/6.10 & 3.99 & 1.776 & 0/1.0/28.0 & 7.71/6.11 & 4.00 \\
\midrule
PocketTTS~\cite{pockettts} & preset / EN & 0.769 & -- & 7.81/-- & 4.43 & 0.872 & -- & 7.85/-- & 4.27 \\
Kitten-Mini~\cite{kittentts} & preset / EN & 2.363 & -- & 7.43/-- & 4.07 & 0.815 & -- & 7.39/-- & 4.19 \\
Piper~\cite{piper} & preset / EN & 0.430 & -- & 7.90/-- & 4.33 & 0.151 & -- & 7.91/-- & 4.21 \\
\bottomrule
\end{tabular}}
\end{table}
\end{landscape}

\end{document}